\documentclass[aps,prd,onecolumn,superscriptaddress,longbibliography,nofootinbib,10pt]{revtex4-2}
\usepackage{graphicx,longtable,mathrsfs,array}
\usepackage[hidelinks]{hyperref}
\usepackage{amsmath}
\usepackage[dvipsnames]{xcolor}
\usepackage{mathrsfs}
\usepackage{graphicx}
\usepackage{amssymb}
\usepackage{orcidlink}
\usepackage{comment}
\usepackage[normalem]{ulem}

\newcommand{\be}{\begin{equation}}
\newcommand{\ee}{\end{equation}}
\newcommand{\bea}{\begin{eqnarray}}
\newcommand{\eea}{\end{eqnarray}}
\newcommand{\Beq}{\begin{equation}\begin{aligned}}
\newcommand{\Eeq}{\end{aligned}\end{equation}}

\newcommand{\mpl}{M_{\rm pl}}

\usepackage{color}
\usepackage{ifthen}
\newboolean{editorial}
\setboolean{editorial}{true}
\newcommand{\editorial}[2]{\ifthenelse{\boolean{editorial}}{\textcolor{red}{[\textsf{\textbf{{#1}}}: }\textcolor{blue}{\textsf{{#2}}}\textcolor{red}{]}}{}}

\newcommand{\dd}{\, {\rm d}}

\newcommand{\okina}{\textquoteleft}

\begin{document}
\title{Testing the Limits of Neutrino-Assisted Early Dark Energy}
\author{Mary~Gerhardinger\,\orcidlink{0000-0001-9359-5960}}
\email{maryge@sas.upenn.edu}
\affiliation{Center for Particle Cosmology, Department of Physics and Astronomy,
University of Pennsylvania, Philadelphia, Pennsylvania 19104, USA}

\author{Tanvi Karwal}
\affiliation{Kavli Institute for Cosmological Physics, Enrico Fermi Institute,
University of Chicago, 5640 South Ellis Avenue, Chicago, IL, 60637, USA}

\author{Justin Khoury}
\email{jkhoury@upenn.edu}
\affiliation{Center for Particle Cosmology, Department of Physics and Astronomy,
University of Pennsylvania, Philadelphia, Pennsylvania 19104, USA}

\author{Meng-Xiang Lin\,\orcidlink{0000-0003-2908-4597}}\altaffiliation{CITA National Fellow}
\email{mengxiang\_lin@sfu.ca}
\affiliation{Department of Physics, Simon Fraser University, Burnaby, British Columbia, V5A 1S6, Canada}
\affiliation{Canadian Institute for Theoretical Astrophysics (CITA), University of Toronto, 60 St George Street, Toronto, Ontario M5S 3H8, Canada}

\author{Jeremy Sakstein\,\orcidlink{0000-0002-9780-0922}} \email{sakstein@hawaii.edu}
\affiliation{Department of Physics \& Astronomy, University of Hawai\okina i, Watanabe Hall, 2505 Correa Road, Honolulu, HI, 96822, USA}

\author{Mark Trodden\,\orcidlink{0000-0001-6864-6711}}
\email{trodden@upenn.edu}
\affiliation{Center for Particle Cosmology, Department of Physics and Astronomy,
University of Pennsylvania, Philadelphia, Pennsylvania 19104, USA}

\begin{abstract}
The Hubble tension may point to new physics around matter-radiation equality.
Early Dark Energy (EDE) is a family of models which can relieve this tension through a scalar field that contributes $\sim$10\% of the total energy density around $z \sim 3000$ and rapidly becomes negligible thereafter.
Doing so, however, requires tuning the field's initial conditions so that it becomes dynamical at this epoch and demands an unnaturally small scalar mass.
We study a variant in which the scalar couples to the Standard Model neutrinos: as neutrinos become non-relativistic near equality, their energy density sources the field, supplying a physical trigger for the EDE epoch and potentially alleviating the coincidence problem.
We investigate several realizations of this mechanism.
For convex potentials and trajectories that adiabatically track the effective-potential minimum, the balance between the bare potential and the neutrino coupling bounds the scalar energy density in terms of the neutrino stress-energy trace. Combining this with the effective field theory (EFT) restriction on the coupling yields an estimated upper bound on the peak EDE fraction of order $10^{-2}$ for a benchmark interacting-neutrino mass of $0.5\,\mathrm{eV}$, which is below the $f_{\rm EDE}\sim0.1$ typically required to appreciably alleviate the Hubble tension.
We test this prediction numerically using background-level Monte Carlo Markov Chain (MCMC) analyses for quartic and axion-like potentials, supplemented by background evolution calculations for a sextic potential.
The numerical results favor small EDE fractions for the representative models considered, with the inferred Hubble constant remaining close to its $\Lambda$CDM value. Our results therefore place significant constraints on these realizations of neutrino-assisted EDE, while leaving open the possibility of more general potentials and dynamical trajectories.
\end{abstract}

\maketitle

\section{Introduction}

The so-called \textit{Hubble tension}, referring to the $>5\sigma$ discrepancy between the higher value of the Hubble constant measured using the local distance ladder~\cite{H0DN:2025lyy} and the lower value inferred from cosmic microwave background observations assuming $\Lambda$CDM~\cite{SPT-3G:2025bzu}, remains one of the most pressing issues in cosmology.
This discrepancy may indicate new physics beyond the standard model of cosmology, $\Lambda$CDM, and has motivated a wide range of proposed resolutions, including modifications to the late-time expansion history and new physics in the early universe. We refer the reader to reviews of the Hubble tension, broader $\Lambda$CDM tensions and anomalies, and proposed resolutions~\cite{Verde:2019ivm,DiValentino:2021izs,Perivolaropoulos:2021jda,Schoneberg:2021qvd,Shah:2021onj,Abdalla:2022yfr,Kamionkowski:2022pkx,Poulin:2023lkg,CosmoVerseNetwork:2025alb,Cai:2026swf,Schoneberg:2026eys,Schoneberg:2026vaf}.

In this work, we focus on an early-time solution to the Hubble tension known as \textit{Early Dark Energy} (EDE)~\cite{Karwal:2016vyq,Poulin:2018cxd,Kamionkowski:2022pkx,Poulin:2023lkg,McDonough:2023qcu,Cerqueira:2026epl}. 
To significantly alleviate the tension, the best-fitting EDE models typically peak around MRE and contribute around $f_{\rm EDE}\sim 10\%$ of the total energy density at that peak~\cite{Poulin:2018cxd,lin:2019qug,Smith:2019ihp,Poulin:2023lkg}, after which it decays away rapidly; although some non-decaying models have been proposed~\cite{Sabla:2021nfy,Adil:2022hkj,Brissenden:2023yko,Ramadan:2023ivw,Giare:2026tyk}.  
This additional energy increases the expansion rate of the Universe pre-recombination (in comparison with the expansion rate resulting from $\Lambda$CDM) which in turn shrinks the co-moving size of the sound horizon. 
Consequently, the angular distance to the surface of last scattering also decreases, which means the $H_0$ value inferred from CMB fits must be larger than in $\Lambda$CDM, thereby reducing the Hubble tension.

The redshift range at which EDE must influence the Universe in order to resolve the Hubble tension is extremely narrow, leading many EDE models to face a coincidence problem: they fail to answer why the scalar field turns on when it does. 
Typically, the potential and initial conditions are chosen such that the mass of the field is small enough that the field is frozen on its potential until the expansion rate reaches the size of the mass. 
While the field is frozen, its potential energy remains approximately constant, becoming an increasingly important fraction of the total energy density as matter and radiation redshift. Once the expansion rate drops to the scale of the field's effective mass, the field begins to roll down its potential and oscillate about its minimum, causing its energy density to dilute rapidly.

However, the mass must be tuned to $m_\phi \sim 10^{-27}$ eV for the dynamics of the EDE field to occur at a specific redshift, bringing into question the technical naturalness of the model \cite{Poulin:2018cxd,Smith:2019ihp}.
Quantum corrections will increase the mass of the field unless there are some symmetries protecting it from radiative corrections. 
This has motivated EDE constructions with a built-in trigger, in which the scalar couples to dark matter via a field-dependent mass~\cite{McDonough:2021pdg}, is triggered by the dark-matter transition~\cite{Karwal:2021vpk,Lin:2022phm} (see also~\cite{Niedermann:2021ijp,Bisabr:2025qkt}), 
or couples to thermal relics \cite{Berghaus:2019cls,Berghaus:2022cwf,Kamionkowski:2024axz}.
Here, we investigate an EDE model that attempts to both explain this coincidence and remove the fine-tuning of the mass by coupling the scalar field to neutrinos: neutrino-assisted early dark energy ($\nu$EDE). 
Previous work describes the model, its naturalness, and constraints from particle physics~\cite{Sakstein:2019fmf,CarrilloGonzalez:2020oac, CarrilloGonzalez:2023lma}.

The $\nu$EDE mechanism exploits the coincidence between the neutrino temperature at MRE ($T_\nu\approx0.51$~eV at $z\sim3000$) and the neutrino mass scale probed by KATRIN, which currently constrains the effective electron-neutrino mass to $m_\beta<0.45$~eV~\cite{KATRIN:2024cdt}. By conformally coupling the field to neutrinos, the trace $\rho_\nu-3p_\nu$ of the neutrino stress-energy tensor contributes to the effective potential. As the neutrinos become non-relativistic, the changing neutrino contribution can control the evolution of the field and the timing of its fractional energy-density peak~\cite{CarrilloGonzalez:2020oac}.
This allows for a heavier EDE field that becomes dynamical before MRE ($z > 3000$), while its fractional energy density still peaks around $z \sim 3000$. 
As the neutrino contribution to the effective potential diminishes, the field moves toward the minimum of its bare potential where it subsequently tracks it or oscillates about it, depending on the parameters.

In this paper we derive analytical bounds and investigate several representative potentials to assess whether the neutrino-assisted mechanism can mitigate the Hubble tension with a large enough $f_{\rm EDE}$.\footnote{The viability of the $\nu$EDE mechanism was previously investigated in~\cite{deSouza:2023sqp}, focusing on a quartic potential and an exponential coupling to neutrinos. Considering effects on the background expansion solely, this work found that while a sufficiently large EDE fraction could be obtained, this required the field to be initially frozen, so that the neutrino coupling did not address the coincidence problem. When the neutrino coupling drove the dynamics, the resulting EDE fraction was too small to alleviate the Hubble tension for the parameters they considered. Their calculations and interpretation were subsequently challenged~\cite{CarrilloGonzalez:2023lma}, arguing that the full parameter space had not been explored and that the viability of the mechanism remained an open question.}
For convex potentials and trajectories that adiabatically track the effective-potential minimum, the balance between the bare-potential gradient and the neutrino coupling bounds the scalar energy density in terms of the neutrino stress-energy trace. Combining this with the EFT restriction on the coupling yields an estimated upper bound on the peak EDE fraction of order $10^{-2}$ for a benchmark interacting-neutrino mass of $0.5\,\mathrm{eV}$, below the $f_{\rm EDE}\sim0.1$ typically required to appreciably raise $H_0$.

Because the analytical bound depends on assumptions about the potential and field evolution, we also test its predictions numerically.
Our main question is whether the model  can produce a sufficiently large $f_{\rm EDE}$ within theoretical bounds at the background level, so a full CMB likelihood analysis is not necessary for this purpose.
We therefore perform a background-level MCMC scan over the allowed region for two representative potentials---a quartic potential and a more typical axion-like potential---against cosmological data.
We supplement these scans with background evolution calculations for a sextic potential to test the dependence of our conclusions on the shape of the bare potential.
For both potentials considered in the MCMC, the marginalized posteriors favor small EDE fractions and show no evidence of a region with sufficiently large $f_{\rm EDE}$ and $H_0$ to alleviate the Hubble tension. The sextic calculations yield similarly small peak fractions for the parameters examined.
Although perturbations are subdominant in constraining $f_{\rm EDE}$ relative to theoretical considerations, we also derive and implement the coupled linear perturbation equations and calculate the CMB temperature power spectrum for a representative model. We find deviations from $\Lambda$CDM at approximately the $2\%$ level, as discussed in Appendix~\ref{appendixA:perturbations}.

The paper is organized as follows. 
In Sec.~\ref{sect:model} we present the model and its background dynamics, describing how the neutrino drives the dynamics of the scalar field. 
In Sec.~\ref{sect:bounds} we analytically derive the bounds on the parameters of the model and the resulting upper limit on $f_{\rm EDE}$. 
In Sec.~\ref{sect:numerics} we detail the numerical specifics of the MCMC setup and report the results in Sec.~\ref{sect:results}, and we discuss the conclusions in Sec.~\ref{sect:discussion}.

\section{Model Details}
\label{sect:model}

In this section, we introduce the action and background equations of motion for $\nu$EDE, followed by the neutrino-scalar coupling function and the scalar potentials considered in our analysis.

\subsection{Action and Equation of Motion}

The action for $\nu$EDE is
\begin{equation}
\label{eq:action}
S=\int\dd^4 x\sqrt{-g}\left[\frac{\mpl^2}{2}R(g)-\frac12\nabla_\mu \phi \nabla^\mu\phi-V(\phi)\right]+S_{\rm b}[\psi_{i\ne\nu};g_{\mu\nu}]+S_{\rm DM}[g_{\mu\nu}]+S_\nu[\tilde{g}_{\mu\nu}]\,,
\end{equation}
which corresponds to general relativity with the addition of a scalar field minimally coupled to dark matter and baryons (excluding massive neutrino species) and conformally coupled to neutrinos via the Jordan frame metric $\tilde{g}_{\mu\nu}$. In Eq.~\eqref{eq:action}, $S_{\rm b}$ is the action for the baryon sector (minus neutrinos), and $S_{\rm DM}$ is the action for the dark matter sector, both written with the Einstein frame metric $g_{\mu\nu}$. 
These frames are related to one another through a conformal or coupling function $A(\phi)$
\begin{equation}
\tilde{g}_{\mu\nu}=A^2(\phi)g_{\mu\nu}\,. 
\end{equation}

The hierarchy between the scalar coupling to neutrinos and its couplings to other Standard Model fields is technically natural within the low-energy EFT: radiative corrections involving light neutrinos and Standard Model particles induce ordinary-matter couplings suppressed by~$m_\nu^2/v^2$, in addition to loop factors, where~$ v \simeq246\,\mathrm{GeV}$ is the Higgs vacuum expectation value.\footnote{For example, the usual charged-lepton self-energy diagram with a~$W$ boson and a light neutrino, with an external~$\phi$ leg attached to the neutrino line, gives a coupling of characteristic size~$\beta_\ell^{\rm loop}\sim\beta m_\nu^2/(16\pi^2v^2)$, where the induced interaction is written as~$-\beta_\ell^{\rm loop}(m_\ell/M_{\rm Pl})\delta\phi\bar\ell\ell$. One neutrino-mass factor comes from the scalar vertex and another from the chirality structure of the weak interaction. Higgs-mediated contributions have the same neutrino-mass suppression or stronger, with additional suppression depending on the loop order. Even omitting loop factors,~$m_\nu^2/v^2\simeq1.7\times10^{-23}(m_\nu/\mathrm{eV})^2$. This statement concerns the matter couplings; preserving the required scalar potential is a separate naturalness requirement. For example, a seesaw realization with scalar-dependent right-handed-neutrino masses~$M_N(\phi)$ induces the desired light-neutrino coupling, but generically also produces Coleman–Weinberg corrections of order~$M_N^4(\phi)/(16\pi^2)$, up to logarithms, requiring additional protection or tuning.} We assume that ultraviolet matching generates no larger interactions, and neglect these small couplings in our analysis.

On a Friedmann-Lema\^{i}tre-Robertson-Walker (FLRW) background in coordinate time, the equation of motion (EOM) for the scalar field is~\cite{Sakstein:2019fmf}
\begin{align}
    \ddot\phi+3H\dot\phi+\frac{{\rm d} V(\phi)}{{\rm d}\phi}-\frac{{\rm d}\ln{A(\phi)}}{{\rm d}\phi}\Theta(\nu)&=0\,,
    \label{eq:phi_eom}
\end{align}
with $\Theta(\nu)$ the trace of the neutrino energy-momentum tensor 
\begin{equation}
    \Theta(\nu) = g_{\mu\nu} \Theta(\nu)^{\mu\nu} = -\rho_\nu + 3 p_\nu\,,
\end{equation}
where $\rho_{\nu} = \sum_i \rho_i$ sums over all neutrino species that are coupled to the scalar field.
It is convenient to write Eq.~\eqref{eq:phi_eom} in terms of an effective potential
\begin{equation}
    V_{\text{eff}}(\phi) \equiv V(\phi) - \ln{ A(\phi)} \Theta(\nu) \,,
\end{equation}
so that the Klein-Gordon equation becomes
\begin{equation}
        \ddot{\phi} + 3H \dot{\phi} + \frac{\partial V_{\text{eff}}}{\partial \phi} = 0\,,
    \end{equation}
demonstrating that the scalar's dynamics are governed by $V_{\rm eff}(\phi)$ rather than $V(\phi)$.
The neutrino's density and pressure can be found by integrating over their distribution functions
\begin{equation}
    \rho_\nu(x) = \frac{g_\nu}{2 \pi^2} T_\nu^4 \int_{0}^{\infty} \dd y\, \frac{y^2 (y^2 + x^2)^{1/2}}{e^y + 1}\,, \quad 
    p_\nu(x) = \frac{g_\nu}{6 \pi^2} T_\nu^4 \int_0^{\infty} \dd y \,\frac{y^4}{\sqrt{y^2 + x^2}(e^y + 1)}\,,
\end{equation}
where $g_\nu$ is the neutrino degeneracy, $x = m_\nu / T_\nu$, $m_\nu$ and $T_\nu$ are the neutrino mass and temperature respectively. 
Because the interacting neutrinos decouple while still relativistic, they maintain their Fermi-Dirac distribution for the comoving-momentum, hence our use of the massless distribution function. 
Using these, the trace of the energy momentum tensor can be expressed as 
    \begin{equation}
    \label{eq:theta}
        \Theta(\nu) = - \rho_\nu + 3 p_\nu = \frac{-g_\nu T_\nu^4}{2 \pi^2} \tau\left( \frac{m_\nu}{T_\nu}\right)\,,
    \end{equation}
where 
\begin{equation}
\label{eqn:tau}
    \tau(x) = x^2 \int_{0}^\infty \dd y\, \frac{y^2}{\sqrt{y^2 + x^2}(e^y + 1)}\,.
\end{equation}

The role of the neutrino coupling can be understood through the evolution of $\Theta(\nu)$. When neutrinos are relativistic, their stress-energy trace is suppressed relative to their energy density, whereas for non-relativistic neutrinos $|\Theta(\nu)|$ approaches $\rho_\nu$. As the Universe expands, the changing neutrino contribution modifies the effective potential and shifts its minimum. For the coupling considered below, the field is initially held close to the minimum of the coupling function. As the neutrino contribution weakens, the bare potential becomes increasingly important and the field evolves toward its minimum. This evolution can produce a peak in the fractional scalar energy density around MRE.

Unlike conventional EDE, this mechanism does not require the field to become dynamical precisely around MRE. In the regime studied here, the field can become dynamical much earlier than MRE, while the neutrino coupling determines the subsequent evolution and the timing of the EDE peak. This requires the gradient of the bare potential to remain sufficiently small so that the evolution near MRE is driven by the neutrino coupling, a condition we quantify in Sec.~\ref{sect:bound_lambda}. We also discuss a coupling-dominated regime in Sec.~\ref{sect:bounds}, where the bare potential is always subdominant to the coupling. 

\begin{figure}[h!]
    \centering
    \includegraphics[height=3in]
    {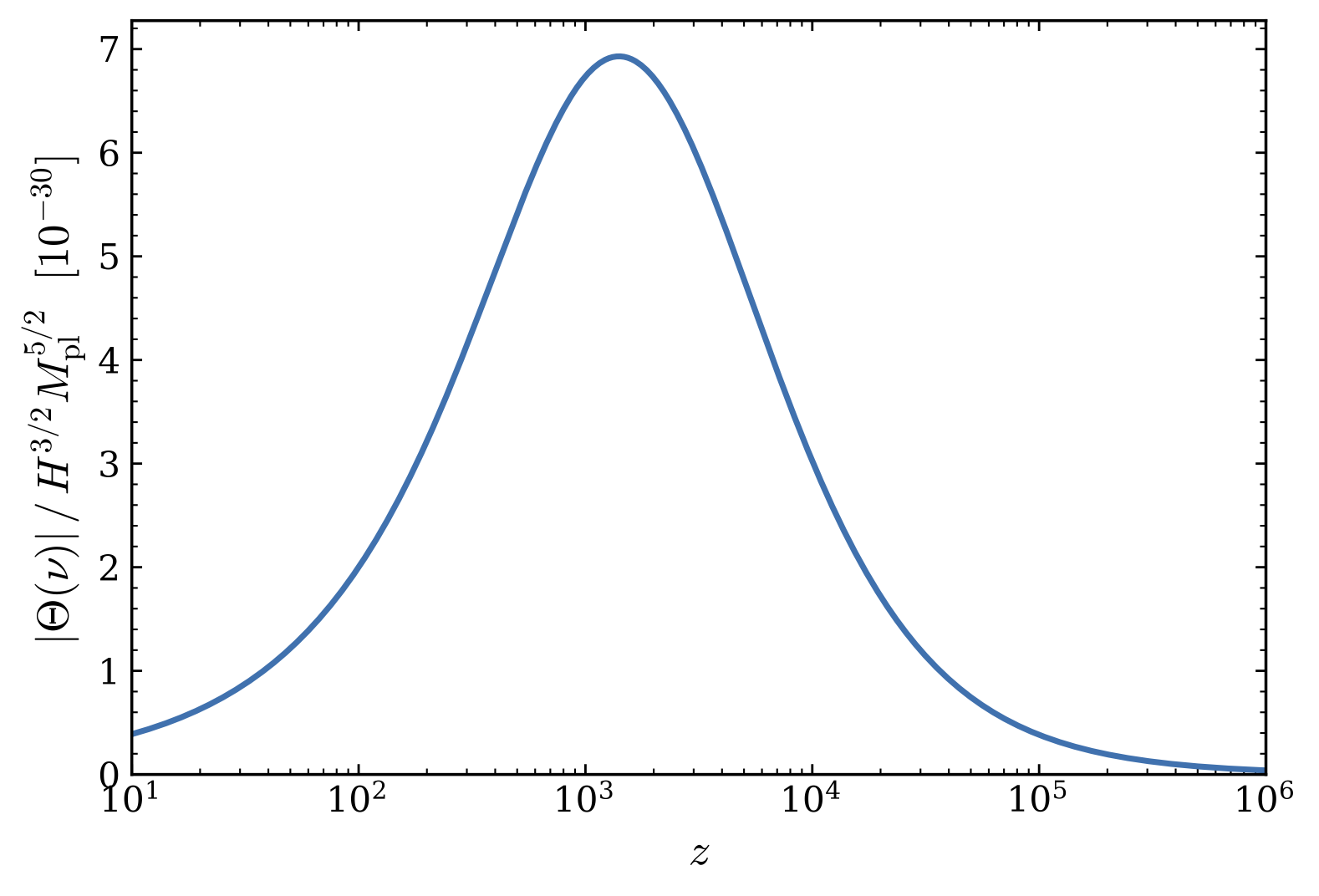}
    \caption{The dimensionless combination $|\Theta(\nu)|/(H^{3/2}M_{\rm pl}^{5/2})$ that sources the scalar field's density parameter as a function of redshift, evaluated with the frozen (massless) neutrino distribution for $m_\nu=0.5$~eV.}
    \label{fig:thetavsz}
    \end{figure}

The $\nu$EDE mechanism is most-easily seen by rewriting the equation of motion \eqref{eq:phi_eom} in terms of e-folds, $N=\ln a$:
    \begin{equation}
        \phi''+\left(3+\frac{H'}{H}\right)\phi' + \frac{1}{H^2} \frac{{\rm d}V}{{\rm d}\phi}=\frac{{\rm d} \ln{A(\phi)}}{{\rm d}\phi}\frac{\Theta(\nu)}{H^2}\,,
    \end{equation}
where primes denotes derivatives with respect to $N$. To illustrate how the neutrino transition can produce a peak in the scalar energy density, consider a quartic potential, $V(\phi)=\lambda\phi^4/4$, with an approximately constant logarithmic slope~${\rm d}\ln A/{\rm d}\phi$. If the field tracks the minimum of its effective potential, its density parameter scales as~\cite{CarrilloGonzalez:2020oac}
\begin{equation}
\Omega_\phi\propto\left[\frac{|\Theta(\nu)|}{H^{3/2}M_{\rm pl}^{5/2}}\right]^{4/3}\,,
\end{equation}
up to factors depending on the neutrino coupling and quartic self-coupling. In this limit, the redshift evolution of~$\Omega_\phi$ is governed by the combination $|\Theta(\nu)|/(H^{3/2}M_{\rm pl}^{5/2})$, shown in Fig.~\ref{fig:thetavsz}.
At early times, neutrinos are relativistic, with $x=m_\nu/T_\nu\ll1$. In this limit, $\tau(x)\propto x^2$ and $|\Theta(\nu)|\propto m_\nu^2T_\nu^2\propto(1+z)^2$. During radiation domination, $H\propto(1+z)^2$, so the combination $|\Theta(\nu)|/H^{3/2}$ grows as the Universe expands. Once neutrinos become non-relativistic, $|\Theta(\nu)|\simeq\rho_\nu\propto(1+z)^3$. During matter domination, $H\propto(1+z)^{3/2}$, so $|\Theta(\nu)|/H^{3/2}$ decreases as the Universe expands. Consequently, this combination peaks around $T_\nu\sim m_\nu$, which occurs near MRE for $m_\nu\simeq0.5$~eV, as illustrated in Fig.~\ref{fig:thetavsz}.
This illustrates the central motivation for $\nu$EDE: the neutrino transition provides a physical mechanism for producing a peak in the scalar's fractional energy density around MRE, without requiring the scalar mass to be tuned so that the field becomes dynamical at precisely that epoch. The precise response depends on the bare potential and the coupling function, but the analytical bounds derived below do not rely on this particular quartic scaling.

\subsection{Coupling Function}
\label{subsect:couplingfunction}

We now specify the neutrino-scalar coupling function introduced above. Our choice is motivated by the requirement that the neutrino coupling drives the field's evolution while remaining within the regime of validity of the effective field theory (EFT). We follow the minimal setup of~\cite{CarrilloGonzalez:2020oac}, in which the scalar couples to a single massive neutrino species.

At high redshifts, the trace of the neutrino stress-energy tensor scales as $\rho_\nu-3p_\nu\propto m_\nu^2T_\nu^2$, even when neutrinos are relativistic. Consequently, the neutrino contribution to the effective potential becomes increasingly important toward the past. For a monotonic coupling, such as $A(\phi)=\exp(\beta\phi/\mpl)$, this can drive the minimum of the effective potential to increasingly large field values, eventually taking the scalar outside the regime where the coupling can be described by a controlled EFT expansion.

We avoid this problem by choosing a coupling function with a minimum at $\phi=\bar\phi>0$. At early times, when the neutrino contribution dominates the effective potential, the scalar is held near $\bar\phi$ rather than being driven to arbitrarily large field values. As the neutrino contribution weakens, the bare potential becomes increasingly important and the effective minimum moves away from $\bar\phi$.

We adopt the simplest quadratic coupling with this property, normalized such that $A(0)=1$ and $A'(0)=-\beta/\mpl$:
\begin{equation}
    \label{eqn:couplingfunction}
    A(\phi)=1-\frac{\beta\phi}{\mpl}
    +\frac{\beta\phi^2}{2\mpl\bar\phi}\,.
\end{equation}
This function has a minimum at $\phi=\bar\phi$, where $A'(\bar\phi)=0$.

The coupling is treated as an EFT expansion in $\phi/\mathcal{M}$, where $\mathcal{M}=\mpl/\beta$. Requiring the field to remain within the controlled regime, $|\beta\phi/\mpl|\lesssim1$, throughout its evolution constrains its excursion. For trajectories confined to $0\leq\phi\leq\bar\phi$, this gives
\begin{equation}
    \xi \equiv\frac{\beta\bar\phi}{\mpl}\lesssim1\,.
\label{cdef}
\end{equation}
We use $\xi=0.9$ in our fiducial numerical simulations.

\subsection{Potentials}
\label{sec:potentials}

To investigate whether our conclusions depend on the shape of the bare potential, we consider two qualitatively different choices. First, motivated by the earlier studies of $\nu$EDE~\cite{Sakstein:2019fmf,CarrilloGonzalez:2020oac,deSouza:2023sqp}, we consider a pure quartic potential,
\begin{equation}
    V(\phi)=\frac{\lambda}{4}\phi^4\,,
    \label{eq:Vquad}
\end{equation}
where $\lambda$ is the quartic self-coupling. In contrast to the analysis in~\cite{deSouza:2023sqp}, we use the coupling function introduced in Sec.~\ref{subsect:couplingfunction} rather than an exponential coupling. Second, we consider the axion-like potential commonly used in conventional EDE models~\cite{Poulin:2018cxd,Smith:2019ihp},
\begin{equation}
    V(\phi)=m^2f^2\Big[1-\cos(\phi/f)\Big]^n\,,
    \label{eq:Vaxion}
\end{equation}
where $f$ is the decay constant and $m$ sets the overall scale of the potential. We fix $n=3$, as commonly adopted in EDE analyses, which provides a better fit than $n=2$ in earlier studies~\cite{Smith:2019ihp}. Near its minimum, this potential scales as $V\propto\phi^{2n}$, so the oscillating field dilutes faster than radiation for $n=3$, unlike the quartic potential. We also consider a pure sextic potential in Appendix~\ref{app:potential_shape}. Although this has the same leading behavior near the minimum as the $n=3$ axion-like potential, it is unbounded rather than periodic, providing an additional test of the dependence of our conclusions on the shape of the bare potential.

\section{Analytical Bounds}
\label{sect:bounds}
In this section we explore the degree to which $\nu$EDE may provide the requisite $\sim10\%$ contribution to the Universe's energy budget around recombination by imposing two requirements:
\begin{enumerate}
    \item The construction remains a valid effective field theory (EFT), and
    \item The scalar field's dynamics near matter-radiation equality are driven by the coupling to neutrinos rather than by the bare potential.
\end{enumerate}

We characterize the $\nu$EDE dynamics by the steepness of the bare potential (set by $\lambda$ for the quartic potential and $m$ and $f$ for the axion-like potential) and by the strength of the neutrino coupling $\beta$. This yields four regimes, summarized in Table~\ref{tab:lambda_beta_regions}. These are as follows:

\begin{table}[t]
\centering
\renewcommand{\arraystretch}{1.4}
\begin{tabular}{|l|c|c|}
\hline
  & Coupling $\beta$ small & Coupling $\beta$ large \\
\hline
Bare potential steep   & (1) Canonical EDE              & (2) Neutrino-assisted EDE \\
\hline
Bare potential shallow & (3) Overdamped/late turn-on & (4) Coupling-dominated \\
\hline
\end{tabular}
\caption{Classification of the four dynamical regimes according to the steepness of the bare scalar potential and the strength of the neutrino--scalar coupling.}
\label{tab:lambda_beta_regions}
\end{table}

\begin{figure}[h!]
    \centering
    \includegraphics[height=2.75in]
    {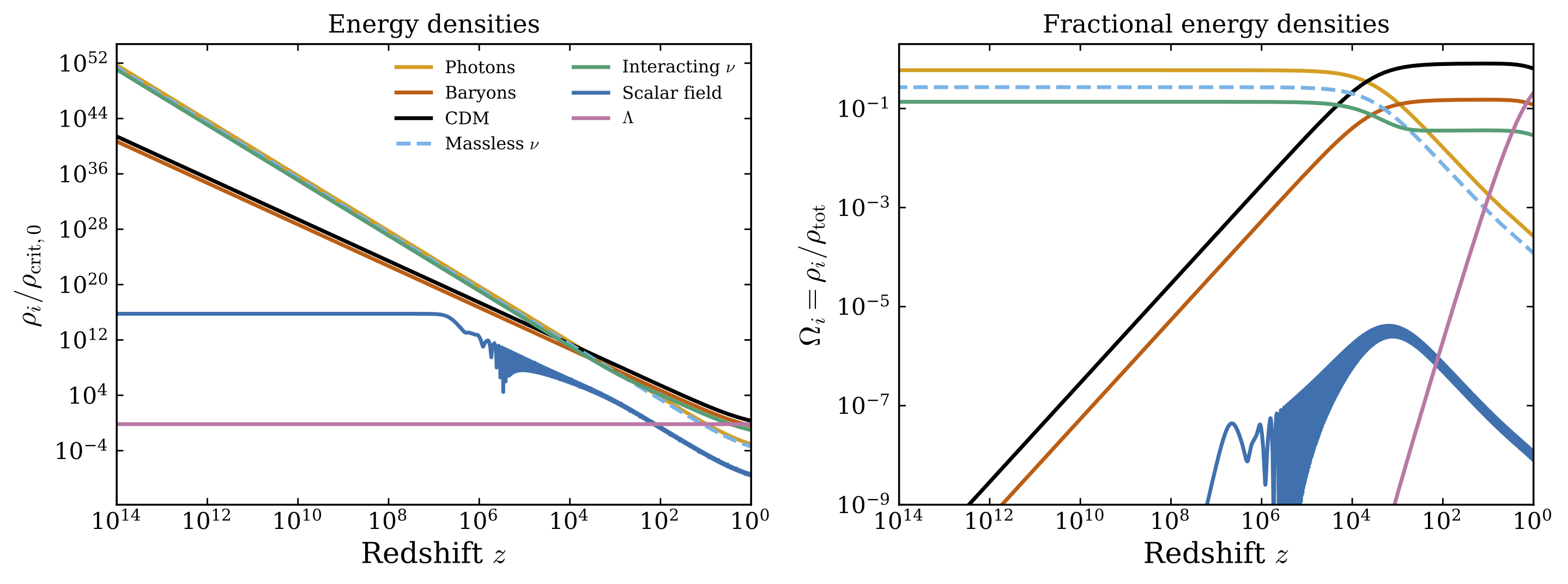}
    \caption{The energy densities of each component throughout the simulation for our fiducial $\nu$EDE model, using the quartic potential with $\ln\beta = 7.8, m_\nu = 0.5\,\mathrm{eV}, \log_{10}\alpha = 18$ (model parameters defined in Sec.~\ref{sect:parameter_space}). This demonstrates the $\nu$EDE behavior of interest, where the field becomes dynamical well before MRE, the neutrino coupling controls the evolution of its fractional energy density, which peaks around MRE, and the scalar subsequently dilutes faster than matter.
  }
    \label{fig:energydensity}
    \end{figure}

\begin{enumerate}
    \item \textbf{Canonical EDE:} The contribution  of the bare potential to $f_{\rm EDE}$ dominates over any contribution arising from the coupling with neutrinos. The EDE scalar field begins to roll when the Hubble radius is smaller than its mass, $m^2 = \dd^2 V(\phi)/\dd\phi^2$. In this case, the scalar field can resolve the Hubble tension for a specifically tuned mass parameter which causes the field to become dynamic around MRE, oscillate around its minimum, and dilute away quickly, but the neutrino dynamics are irrelevant. This regime is therefore equivalent to the canonical EDE scenario.  
    \item \textbf{Neutrino-assisted EDE:} 
    The curvature of the bare potential is sufficiently large for the field to become dynamical before MRE, while its gradient is sufficiently small that the neutrino coupling keeps the field near~$\bar\phi$ (Sec.~\ref{sect:bound_lambda}). The field can therefore track or oscillate about the minimum of the effective potential, which shifts toward the bare-potential minimum as the neutrino contribution weakens. Consequently, the neutrino transition, rather than the bare potential, determines the timing of the peak in $f_{\rm EDE}$, avoiding the usual EDE coincidence problem. Figure~\ref{fig:energydensity} illustrates the corresponding evolution of the scalar field's energy density.
    \item \textbf{Overdamped/late-turn-on regime:} Both the strength of the neutrino coupling and the bare potential are small enough such that the field is overdamped until sometime after MRE. This is not a regime of interest because it does not resolve the Hubble tension. 
    \item \textbf{Coupling-dominated regime:} The bare potential is sufficiently shallow that, in the absence of the neutrino coupling, the field would remain overdamped until after MRE. However, the neutrino coupling can drive the field's evolution earlier, with its dynamics depending on the coupling strength and the mass of the interacting neutrino. Unlike regime (2), where the field is already dynamical before MRE, here the neutrino coupling controls the onset of its evolution. 
\end{enumerate}

We focus in this work on regimes (2) and (4) where the neutrino dynamics drive the scalar field's behavior around MRE. 

\subsection{EFT Bound on the Neutrino-Scalar Coupling}
\label{sect:bound_beta}

As discussed in Sec.~\ref{subsect:couplingfunction}, validity of the coupling expansion requires $\xi=\beta\bar\phi/\mpl\lesssim1$. We impose this condition throughout our analysis, thereby restricting the field excursion to the regime where the effective field theory remains under control.

Radiative corrections to the scalar potential present a separate naturalness issue. Light-neutrino loops generate a scalar mass correction $\delta m_\phi^2\sim(\beta^2/4\pi^2)(m_\nu/\mpl)^2m_\nu^2$. However, the electroweak operator $y_\nu A(\phi)\bar L H\nu$ also generates a Higgs-dependent interaction, leading to a parametrically larger two-loop correction $\delta m_\phi\sim\beta(m_\nu/v)(m_h^2/\mpl)\sim\beta\,10^{-17}m_\nu$, where $v\simeq246$~GeV. This correction can exceed the scalar mass required by the mechanism, and controlling it would require additional protection or a suitable ultraviolet completion. We therefore do not impose radiative stability of the scalar potential as a constraint on our parameter space.

\subsection{Neutrino-Driven Dynamics: Bound on the Bare-Potential Gradient}
\label{sect:bound_lambda}

To characterize the regime in which the neutrino coupling controls the scalar field's evolution near MRE, we estimate how strongly the bare-potential gradient displaces the field from the minimum of the coupling function.

Near $\bar{\phi}$ the neutrino coupling acts as a restoring force. 
Evaluating the coupling function Eq.~\eqref{eqn:couplingfunction} at $\bar\phi$ gives $A'(\bar\phi)=0$ and $A''(\bar\phi)=\beta/(\mpl\bar\phi)$, with $A(\bar\phi)=1-\xi/2$ and $\xi\equiv\beta\bar\phi/\mpl$.
Since $A'(\bar\phi)=0$, the neutrino term in the effective potential, $\ln A(\phi)\,(\rho_\nu-3p_\nu)$ contributes a restoring mass
\begin{equation}
    m_{\nu,\rm eff}^2 = \frac{A''(\bar\phi)}{A(\bar\phi)}\,(\rho_\nu-3p_\nu)
    = \frac{\beta}{\mpl\,\bar\phi\,A(\bar\phi)}\,(\rho_\nu-3p_\nu)\,.
    \label{eq:mnueff}
\end{equation}
Writing $\phi_{\min}=\bar{\phi}+\delta$ and assuming the neutrino-induced curvature dominates near $\bar{\phi}$, balancing the gradient of the bare potential against this restoring mass gives $\delta\simeq-V'(\bar{\phi})/m_{\nu,\mathrm{eff}}^2$\,.
Within this linearized approximation, requiring $|\delta|\lesssim\bar{\phi}$ gives the illustrative condition
\begin{equation}
    \big|V'(\bar\phi)\big| \;\lesssim\; m_{\nu,\rm eff}^2\,\bar\phi
    = \frac{\beta}{\mpl\,A(\bar\phi)}\,(\rho_\nu-3p_\nu)\big|_{\rm MRE}\,,
    \label{eq:driving_general}
\end{equation}
where the last equality used Eq.~\eqref{eq:mnueff} and the factor of $\bar\phi$ cancels.
This provides a useful estimate for identifying the coupling-driven regime, but is not a necessary condition for neutrino-driven evolution.~In particular, we will not rely upon it when deriving the bound on $f_{\rm EDE}$ below.

\subsection{Peak EDE fraction from the potential at the minimum}

We now derive an upper bound on the peak EDE fraction using the condition for equilibrium at the effective-potential minimum, convexity of the bare potential, and the EFT restriction on the neutrino coupling.

For the neutrino-driven trajectories of interest, we assume that the field adiabatically tracks the effective minimum $\phi_{\min}$ with negligible kinetic energy. Under these assumptions, the scalar energy density at the peak is approximately given by the potential evaluated at the minimum,
\begin{equation}
    \rho_\phi^{\rm peak}\simeq V(\phi_{\rm min})\,.
    \label{eq:rhopeak_vmin}
\end{equation}
For a convex potential with $V(0)=0$, the potential at the minimum is bounded by its gradient there,
\begin{equation}
    V(\phi_{\rm min})=\int_0^{\phi_{\rm min}}\!V'(\phi)\,\dd\phi
    \;\le\;\phi_{\rm min}\,V'(\phi_{\rm min})\,.
    \label{eq:convexity}
\end{equation}
The exact condition for the effective minimum, $V_{\rm eff}'(\phi_{\rm min})=0$, relates the bare gradient to the neutrino trace,
\begin{equation}
    V'(\phi_{\rm min})=-\frac{A'(\phi_{\rm min})}{A(\phi_{\rm min})}\,(\rho_\nu-3p_\nu)\,.
    \label{eq:minexact}
\end{equation}
Combining Eqs.~\eqref{eq:rhopeak_vmin}--\eqref{eq:minexact}, the peak EDE fraction obeys
\begin{equation}
    f_{\rm EDE}\simeq\frac{V(\phi_{\rm min})}{\rho_{\rm tot}}
    \;\lesssim\;\frac{\phi_{\rm min}\,|A'(\phi_{\rm min})|}{A(\phi_{\rm min})}\,
    \frac{\rho_\nu-3p_\nu}{\rho_{\rm tot}}\,.
    \label{eq:fede_vmin}
\end{equation}

We can evaluate this prefactor for the quadratic coupling function Eq.~\eqref{eqn:couplingfunction} considered here. 
Using Eq.~\eqref{eqn:couplingfunction}, the coupling and its derivative at the minimum are
\begin{equation}
    A(\phi_{\rm min})=1-\xi\,u+\tfrac{1}{2}\xi\,u^{2}\,,\qquad
    A'(\phi_{\rm min})=\frac{\beta}{\mpl}\,(u-1)\,,
    \qquad u\equiv\frac{\phi_{\rm min}}{\bar\phi}\,,
\end{equation}
where~$\xi = \beta\bar\phi/\mpl$ was defined in~\eqref{cdef}.
Since $\phi_{\rm min}=u\bar\phi$, the field-value and decay-constant factors combine and the prefactor becomes a pure function of $u$,
\begin{equation}
    \frac{\phi_{\rm min}\,|A'(\phi_{\rm min})|}{A(\phi_{\rm min})}
    =\frac{\xi\,u(1-u)}{1-\xi\,u+\tfrac{1}{2}\xi\,u^{2}}\,,
    \label{eq:prefactor}
\end{equation}
so that
\begin{equation}
    f_{\rm EDE}\;\lesssim\;\frac{\xi\,u(1-u)}{1-\xi\,u+\tfrac{1}{2}\xi\,u^{2}}\,
    \frac{\rho_\nu-3p_\nu}{\rho_{\rm tot}}\bigg|_{\rm peak}\,.
    \label{eq:fede_vmin_final}
\end{equation}

For trajectories with $0\leq u\leq 1$, the prefactor is maximized at $u_*=(2-\sqrt{4-2\xi})/\xi$, giving approximately $0.35$ for our fiducial $\xi=0.9$ and $\sqrt{2}-1\simeq 0.41$ at the EFT boundary $\xi=1$:
\begin{equation}
    \label{eq:fedeforfiducial}
    f_{\rm EDE}\;\lesssim\;0.41\,
    \left.\frac{\rho_\nu-3p_\nu}{\rho_{\rm tot}}\right|_{\rm peak}\,.
\end{equation}
The interacting neutrino carries the field-dependent effective mass $m_\nu(\phi)=A(\phi)\,\bar m_\nu$,
running from $A(\bar\phi)\,\bar m_\nu=(1-\xi/2)\,\bar m_\nu$ while the field is pinned at $\bar\phi$ up to $\bar m_\nu$ as it rolls to $\phi=0$. 
Evaluating the Fermi--Dirac energy density and pressure of a single massive species~\cite{Lesgourgues:2006nd} self-consistently along the trajectory, $(\rho_\nu-3p_\nu)/\rho_{\rm tot}$ rises monotonically as the neutrinos become non-relativistic, so its maximum falls at the low-redshift edge of the EDE-active window.
Because only an EDE contribution injected \emph{before} recombination can reduce the sound horizon and thereby address the Hubble tension, we evaluate the bound over the pre-recombination window $z\gtrsim1000$.
For $\bar m_\nu=0.5$~eV,
\begin{equation}
    \max_{1000\,\le\,z\,\le\,z_{\rm eq}}
    \frac{\rho_\nu-3p_\nu}{\rho_{\rm tot}}\simeq 2.04\times10^{-2}\,,
\end{equation}
so that, combining with the maximized prefactor,
\begin{equation}
    f_{\rm EDE}\big|_{\rm peak}\;\lesssim\;0.71\times10^{-2}\qquad(\xi=0.9)\,,
    \label{eq:fede_peak}
\end{equation}
rising to $0.84\times10^{-2}$ at the EFT boundary $\xi\lesssim1$. 
This bound depends only on the neutrino trace near recombination and the EFT-limited coupling, not on the shape of the bare potential, so it applies equally to the quartic and axion-like cases, and it lies approximately an order of magnitude below the $f_{\rm EDE}\sim0.1$ required to appreciably raise $H_0$.

The redshift down to which the neutrino coupling holds the field, and hence the full EDE-active window, depends on the potential.
For the quartic potential the field is released near equality and its fractional energy density peaks around MRE ($z\gtrsim1000$), so the tension-relevant bound above applies directly.
Extending the window to the quartic release at $z\simeq500$ raises the trace maximum only to $2.8\times10^{-2}$, i.e.\ $f_{\rm EDE}\lesssim1.0\times10^{-2}$.
For the axion-like potential, by contrast, the small bare potential favored by the data lets the neutrino-induced well pin the field at $\bar\phi$ well past equality, so the field remains dynamical deep into matter domination. 
In the sampled solutions, its fractional energy density peaks only at $z\sim14$, well after recombination.
At such late epochs the neutrino trace is larger (already reaching $(\rho_\nu-3p_\nu)/\rho_{\rm tot}\simeq3.6\times10^{-2}$ by $z\simeq50$, so that
$f_{\rm EDE}\lesssim1.3\times10^{-2}$ for $\xi=0.9$), but this bounds the \emph{total} EDE the field produces rather than the tension-relevant fraction. 
We quote it only for comparison with the numerical results: an EDE component peaking this long after recombination cannot reduce the sound horizon and so does nothing for the Hubble tension, and in any case extending the window relaxes the bound only modestly ($1.0\times10^{-2}\to1.3\times10^{-2}$).

Our analytical bound applies to convex potentials with $V(0)=0$ and trajectories that adiabatically track the effective-potential minimum with negligible kinetic energy. This raises the question of whether a larger peak EDE fraction can be obtained by relaxing these assumptions or modifying the model parameters.
We explored this possibility by increasing $\xi$ beyond the EFT bound, changing the functional form of the conformal coupling, and increasing the interacting-neutrino mass. None of the cases examined produced the requisite $f_{\rm EDE}\sim10\%$. We also explored a sextic potential, which remains convex but allows us to test the dependence of our results on the shape of the bare potential and the subsequent dilution of the scalar energy density. Our additional results are presented in Appendix~\ref{app:enhancing}. The study of non-convex potentials and more general trajectories is deferred to future work.

\section{Numerical Details}
\label{sect:numerics}

In Sec.~\ref{sect:bounds} we derived an upper bound on the peak EDE fraction for convex potentials in the regime where the scalar field tracks the effective-potential minimum with negligible kinetic energy.
This bound concerns the homogeneous background evolution of the scalar field. Since generating a substantial EDE fraction near MRE is a necessary condition for significantly reducing the sound horizon and alleviating the Hubble tension, it is useful to investigate this requirement before performing a full perturbation-level analysis. We therefore perform background-level simulations and MCMC analyses to explore the peak EDE fractions obtained within the parameter space of our representative models. These calculations allow us to test the applicability of our analytical bound to the numerical solutions and investigate whether trajectories that depart from the tracking regime can generate larger EDE fractions near MRE, while incorporating constraints from cosmological background observables.
Although a full CMB likelihood analysis would be required to assess the cosmological viability of any model producing a sufficiently large EDE fraction, it is not necessary for determining whether the background evolution can generate such a contribution in the first place.

We modified the public Boltzmann code CLASS
\cite{Blas:2011rf,Lesgourgues:2011re} to evolve the scalar field together with
the coupled neutrino species. 
The interacting neutrinos follow geodesics of the Jordan-frame metric so we evolve them in the Jordan frame and transform the relevant quantities ($\rho_\nu,\,p_\nu,\,\delta\rho_\nu,\,\delta p_\nu$) into the Einstein frame.
The scalar field, baryons, photons, and the uncoupled neutrinos on the other hand are evolved in the Einstein frame. 
The base radiation sector comprises two massless neutrinos and a single interacting massive species conformally coupled to the scalar.
We have also derived and implemented the coupled linear perturbation equations, which are presented in Appendix~\ref{appendixA:perturbations}. However, since our primary aim is to determine whether the background evolution can generate a sufficiently large EDE fraction, as discussed above, we restrict the MCMC analysis to background and thermodynamics outputs from CLASS, without computing the CMB or matter power spectra.
We sample the parameter space with the MontePython wrapper~\cite{Brinckmann:2018cvx,Audren:2012wb}, running background-only MCMC with adaptive covariance updating and assessing convergence with the Gelman--Rubin criterion.  All sampled parameters satisfy $R-1<0.05$.

\subsection{Data Sets}
Since we evolve only the background, we use the geometric probes standard in EDE
and Hubble-tension analyses~\cite{Poulin:2023lkg}: baryon acoustic oscillations
(BAO), Type Ia supernovae, and the CMB acoustic scale imposed as a prior.
\begin{enumerate}
    \item \textbf{BAO:} the low-redshift 6dFGS and SDSS MGS measurements~\cite{Beutler:2011hx,Ross:2014qpa} together with the BOSS DR12 galaxy sample~\cite{BOSS:2016wmc}.
    \item \textbf{Supernovae:} the Pantheon+ compilation of Type Ia supernovae~\cite{Brout:2022vxf}, with the absolute magnitude $M$ marginalized as a
    nuisance parameter.
    \item \textbf{CMB acoustic scale:} rather than computing the CMB power
    spectra, we capture the tightest CMB geometric constraint by imposing a
    Gaussian prior on the angular sound horizon $100\,\theta_s$, centered on the Planck value~\cite{Planck:2018vyg}. Note that~$f_{\rm EDE}$ itself is left free and recorded as a derived
    parameter.
\end{enumerate}

Although more recent BAO and supernova data succeed the choices above, as our results show, we are in the regime of severely suppressed $f_{\rm EDE} \sim 10^{-3}$. 
At this level, the specifics of the BAO and supernova data do not impact our conclusions of viability of this model as a solution to the Hubble tension. 
While recent BAO data from the Dark Energy Spectroscopic Instrument show a small preference for EDE \cite{Jhaveri:2026bla}, its effect is far smaller than the two-order-of-magnitude increase in $f_{\rm EDE}$ necessary to resolve the Hubble tension. 

We do not impose a local $H_0$ (SH0ES) prior. 
As we show below, the MCMC results yield small values of $f_{\rm EDE}$ over all parameter space as expected from the theoretical arguments above, and the posterior for $H_0$ remains well below the SH0ES determination. There is therefore no indication in the parameter space explored of a high-$H_0$, high-$f_{\rm EDE}$ region that a SH0ES prior could preferentially select. We consequently expect that including such a prior would primarily introduce tension with the other datasets rather than substantially increase the allowed EDE fraction. We further discuss the robustness to the potential-prior volume effect in Sec.~\ref{sect:prior_volume}.

\subsection{Parameter Space}
\label{sect:parameter_space}

To explore the $\nu$EDE parameter space we vary the $\Lambda$CDM parameters that affect the background expansion: the baryon and cold-dark-matter
densities $\omega_{\rm b}$ and $\omega_{\rm cdm}$ and the reduced Hubble constant $h$.
The remaining $\Lambda$CDM parameters $A_s$, $n_s$, and $\tau_{\rm reio}$ do not affect the background, and are thus fixed at the Planck 2018 values~\cite{Planck:2018vyg}.
The CMB geometry enters only through a Gaussian prior on the derived acoustic scale $100\,\theta_s$.
We leave $h$ free because pinning it would forbid the EDE effect on $H_0$.
In addition, we vary the $\nu$EDE model parameters: the neutrino-scalar coupling strength $\beta$ and the mass $m_\nu$ of the interacting neutrino species.
The coupling is sampled through $\ln\beta$ with a flat prior.
The initial field value is tied to the coupling by $\bar\phi= \xi\,\mpl/\beta$ and we use $\xi=0.9$ in accordance with the EFT considerations outlined in Sec.~\ref{sect:bound_beta}.
The remaining freedom is the shape of the bare potential, which differs between the two models. We describe those parameters  along with the corresponding initial conditions below. 
We use the same cosmological and model set up for the cases with two different potentials so that comparing the two can isolate the effect of the potential shape.
The parameter ranges are chosen to explore the different dynamical regimes discussed in Sec.~\ref{sect:bound_lambda}, including regions where the neutrino coupling controls the scalar evolution and regions where the bare potential becomes important. 
The priors are summarized in Table~\ref{tab:priors}.

In both cases, the field starts at rest ($\dot{\phi}_{\rm ini}=0$), frozen by Hubble
friction until it becomes dynamical.\\

\noindent\textbf{Quartic potential}\par\nobreak\smallskip

For the quartic potential given in  Eq.~\eqref{eq:Vquad}, the scale of the bare potential is set by the quartic coupling $\lambda$. We parameterize the quartic coupling as $\lambda = 3\times10^{-110}\,\alpha$ for numerical convenience and sample $\log_{10}\alpha$ with a flat prior.
The initial field is set at the minimum $\phi_{\rm ini}=\bar{\phi}$, which is a good approximation to the attractive solution in the early universe when neutrino coupling dominates over the bare potential~\cite{Sakstein:2019fmf} and yields stable numerical evolution while avoiding the early universe issues outlined above (Sec.~\ref{sect:bound_beta}).\\

\noindent\textbf{Axion-like potential}\par\nobreak\smallskip

For the axion-like potential Eq.~\eqref{eq:Vaxion}, the scale of the bare potential is set by the mass $m$, which we sample as $\log_{10}m$ with a flat prior.
We keep the power $n=3$ fixed, following the original EDE proposal~\cite{Poulin:2018cxd}.

Writing the field through the angle $\theta=\phi/f$, we set the decay constant equal to the minimum of the coupling function,
\begin{equation}
    f=\bar\phi=\frac{\xi\,\mpl}{\beta},
    \label{eq:f_axion}
\end{equation}
where $\xi=0.9$ is held fixed throughout the parameter scan. The initial field value and velocity are
\begin{equation}
    \phi_{\rm ini}=\bar\phi=f,\qquad
    \dot\phi_{\rm ini}=0,
    \qquad\Longrightarrow\qquad
    \theta_{\rm ini}=\frac{\phi_{\rm ini}}{f}=1,
    \label{eq:phi_ini_axion}
\end{equation}
an $\mathcal{O}(1)$ displacement on the bare potential, as commonly considered in axion-like EDE~\cite{Poulin:2018cxd,Smith:2019ihp}. This choice ensures that $\beta\phi_{\rm ini}/\mpl=\xi=0.9$ across the entire prior, keeping the initial field value within the assumed EFT regime. At sufficiently early times, the neutrino contribution holds the field close to the minimum of its effective potential.

\begin{table}[ht]
\centering
\caption{Priors on the sampled physical parameters; all are flat, specified by their range.
The acoustic scale $100\,\theta_s$ is a \emph{derived} parameter:
in lieu of CMB power spectra we impose a Gaussian likelihood on it, centered on the
Planck~2018 value~\cite{Planck:2018vyg}, while $h$ is sampled directly. The Pantheon+
absolute magnitude $M$ is marginalized as a nuisance parameter with a flat prior $[-30,-10]$.}
\label{tab:priors}
\begin{tabular}{llc}
\hline\hline
Parameter & Prior & Type \\
\hline
$\omega_{\rm b}$              & $[1.5,\,3.0]\times10^{-2}$ & flat \\
$\omega_{\rm cdm}$          & $>0.1$                     & flat \\
$h$                     & $[0.45,\,0.85]$            & flat \\
$\ln\beta$             & $[6,\,10]$                 & flat \\
$m_\nu$ [{\rm eV}]            & $[0,\,15]$                 & flat \\
\hline
$\log_{10}m$ (axion)    & $[2,\,7]$                  & flat \\
$\log_{10}\alpha$ (quartic), $\lambda = 3\times10^{-110}\,\alpha$ & $[13,\,20]$ & flat \\
\hline\hline
\end{tabular}
\end{table}

\subsection{Results}
\label{sect:results}

\begin{figure}[h!]
    \centering
    \includegraphics[height=6in]
    {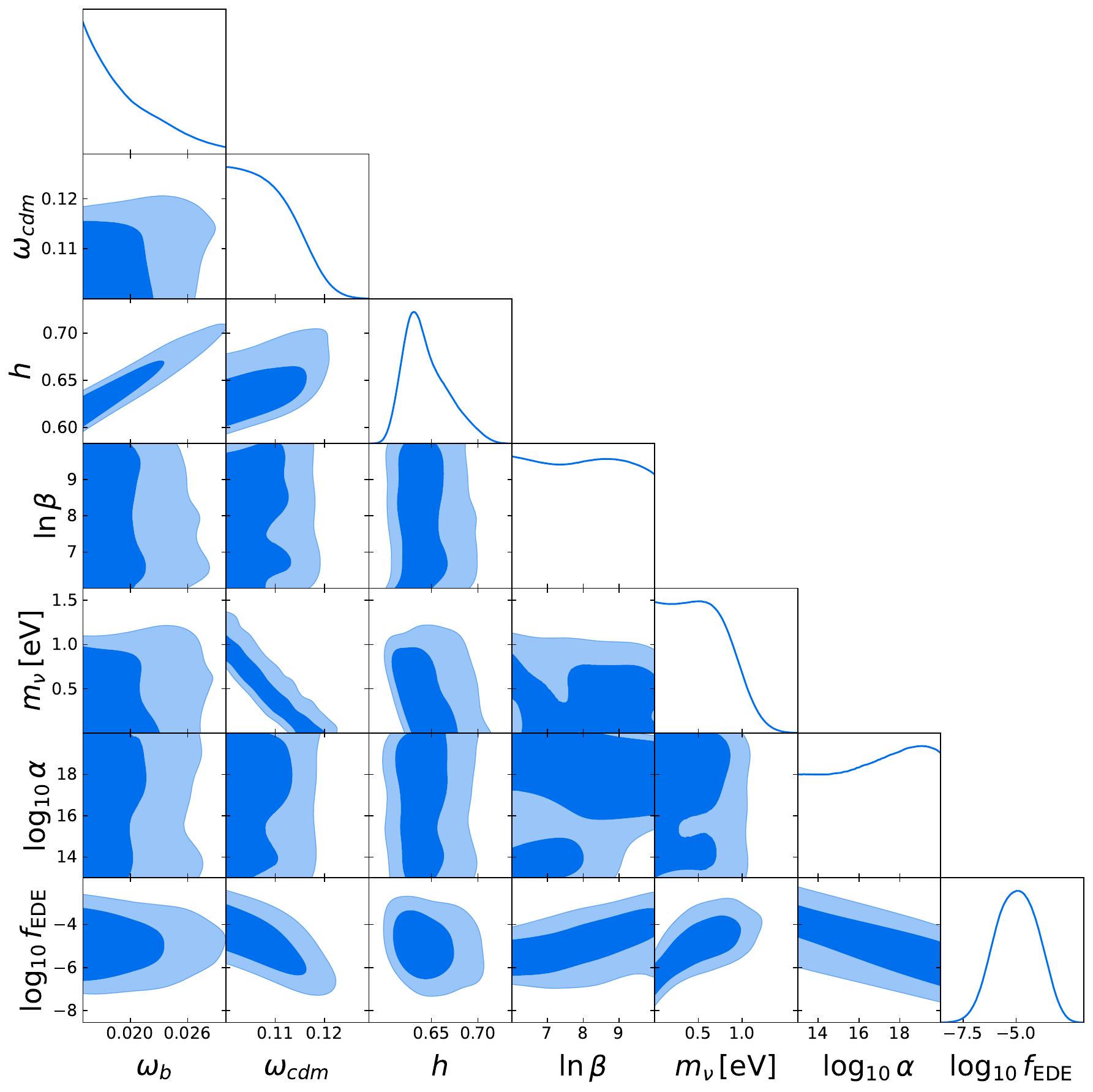}
    \caption{Background-level MCMC posteriors for the quartic potential, with the priors of Table~\ref{tab:priors}; dark and light shading denote the $68\%$ and
    $95\%$ credible regions. The peak EDE fraction is shown as $\log_{10}f_{\rm EDE}$, since in linear scale its posterior is too sharply peaked near zero to be legible. The 1D peak of the EDE fraction is near $f_{\rm EDE}\sim10^{-5}$ and
$f_{\rm EDE}<3.9\times10^{-4}$ ($95\%$~CL).
    }
    \label{fig:mcmc_quartic_full}
    \end{figure}

\begin{figure}[h!]
    \centering
    \includegraphics[height=6in]
    {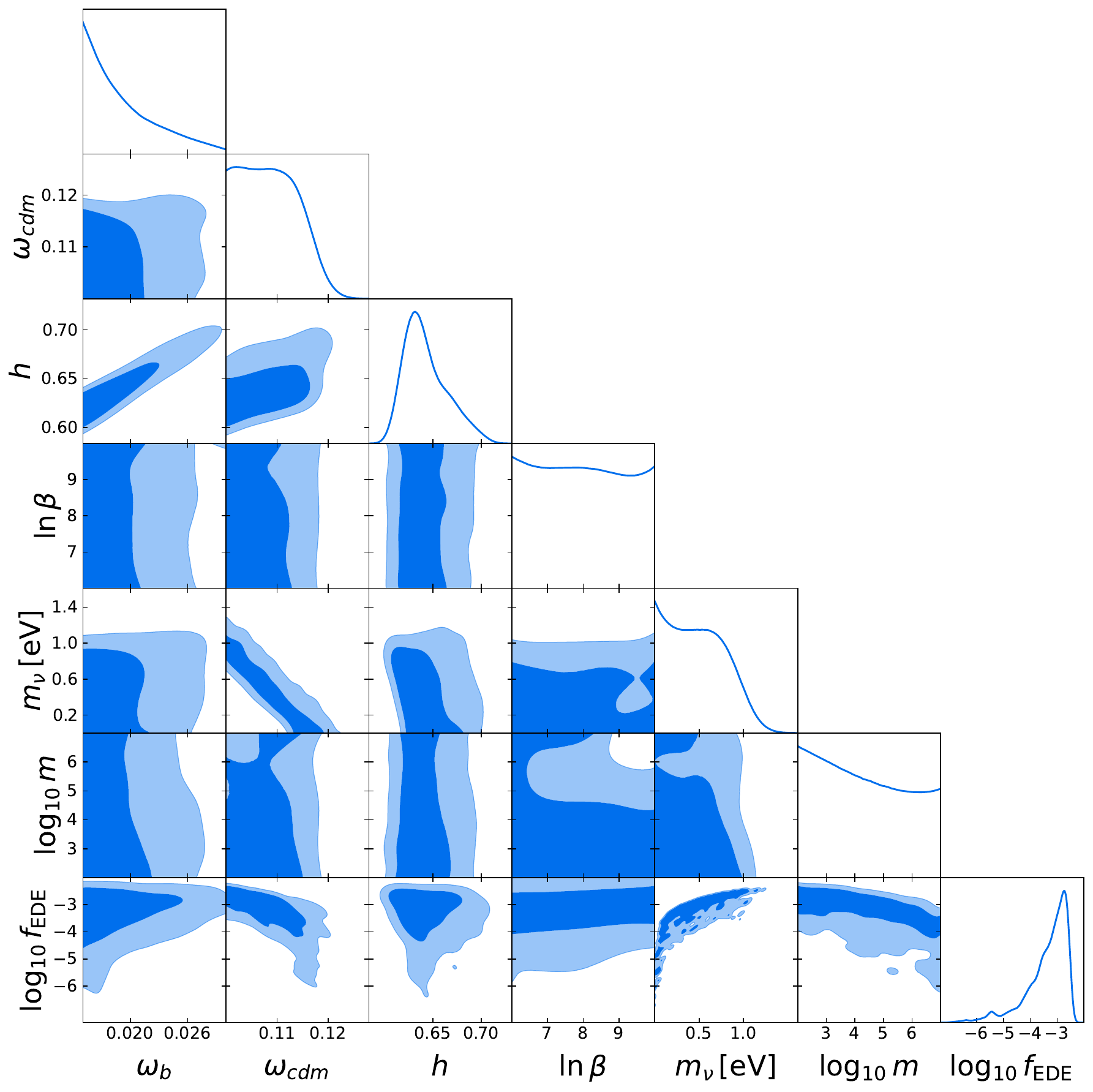}
    \caption{
    Background-level MCMC posteriors for the axion-like potential, with the priors of Table~\ref{tab:priors}. As in the quartic case, the peak EDE fraction is plotted as $\log_{10}f_{\rm EDE}$ because its posterior is concentrated at small $f_{\rm EDE}$. The posterior gives $f_{\rm EDE}<3.0\times10^{-3}$ ($95\%$~CL), about an order of magnitude weaker than the quartic bound, with the larger sampled fractions coming from field configurations whose energy density peaks well after MRE. This figures shows only a selection of parameters referred to in the text. 
    }
    \label{fig:mcmc_axion}
    \end{figure}

Following the priors outlined in Sec.~\ref{sect:parameter_space} and Table~\ref{tab:priors}, we ran background-level MCMC analyses for the quartic and axion-like potentials. The resulting posteriors are shown in Figs.~\ref{fig:mcmc_quartic_full} and \ref{fig:mcmc_axion}, respectively. In both cases, the marginalized posterior for $f_{\rm EDE}$ is concentrated near small values, giving $95\%$ upper limits of $f_{\rm EDE}<3.9\times10^{-4}$ for the quartic potential and $f_{\rm EDE}<3.0\times10^{-3}$ for the axion-like potential. The potential-scale parameters remain weakly constrained, while the interacting-neutrino mass is anticorrelated with $\omega_{\rm cdm}$ for both cases and positively correlated with $f_{\rm EDE}$ for the axion-like potential. Importantly, the Hubble constant remains close to its $\Lambda$CDM value ($h<0.70$ at $2\sigma$), with no significant correlation between $H_0$ and $f_{\rm EDE}$.

These results are consistent with the analytical estimate of Sec.~\ref{sect:bounds}. For both potentials, the background data favor EDE fractions well below the $f_{\rm EDE}\sim0.1$ required to appreciably alleviate the Hubble tension, and we find no indication in the sampled posteriors of a region with both a substantial EDE contribution and a sufficiently large $H_0$ as to reduce the Hubble tension. For the axion-like potential, the largest EDE fractions in the sampled solutions occur at $z\sim14$, well after matter--radiation equality. The field remains potential-dominated and does not undergo the oscillations characteristic of conventional EDE. Consequently, these late peaks do not provide the early-time energy injection required to alleviate the Hubble tension, and do not induce a correlation between $f_{\rm EDE}$ and $H_0$.

\subsection{Robustness to prior volume}
\label{sect:prior_volume}

Because the scalar-sector parameters are only weakly constrained and we exclude a SH0ES prior, this leaves open the possibility that the upper limits quoted above are set by the volume of the prior parameter space rather than preference in data---a known feature of one-sided bounds on derived parameters with flat directions~\cite{Herold:2021ksg,Gomez-Valent:2022hkb,Uggerhoj:2026jet}. 

We address this possibility by comparing marginalized results, which incorporate prior information, with maximum-likelihood results, to determine the extent of the influence of priors. 
A global maximum likelihood is, by construction, insensitive to prior volume, since it involves no marginalization. 
We therefore add to the analysis an additional Gaussian likelihood on $f_{\rm EDE}$, centered at $0.10\pm0.03$, the value required to alleviate the Hubble tension with a width representative of EDE fits to the CMB~\cite{Poulin:2018cxd,lin:2019qug,Smith:2019ihp}. 
We then locate the resulting global best fit with the simulated-annealing minimizer of \textsc{Procoli}~\cite{Karwal:2024qpt}, seeded from the converged covariance matrix
and best fit of the corresponding chain.

This $f_{\rm EDE}$ likelihood would pull the best fit toward the high-$f_{\rm EDE}$ region if one existed.
However, the global maximum-likelihood point returns $f_{\rm EDE}=4.0\times10^{-6}$ (quartic) and $f_{\rm EDE}=2.5\times10^{-3}$ (axion), both far below the imposed central value of $0.10$. 
At the global maximum likelihood, the data $\chi^2$ (for just BAO, supernovae, and the $\theta_s$ prior) is $1413.8$ (quartic) and $1413.7$ (axion), unchanged (to within the minimizer precision, $\Delta\chi^2_{\rm data}\lesssim0.2$) from the no-prior best-fit values $1413.8$ and $1413.5$ respectively.
In each case the fit absorbs a Gaussian penalty of $\Delta\chi^2\simeq11$ from the $f_{\rm EDE}$ likelihood rather than raise $f_{\rm EDE}$ toward $0.10$. 
Therefore, the small numerical $f_{\rm EDE}$ upper bound is not an artifact of prior-volume effects, but a genuine data preference for low $f_{\rm EDE}$---consistent with, and in fact somewhat tighter than, the theoretical ceiling of Sec.~\ref{sect:bounds}.

 \begin{figure}[h!]
    \centering
    \includegraphics[height=2.25in]
    {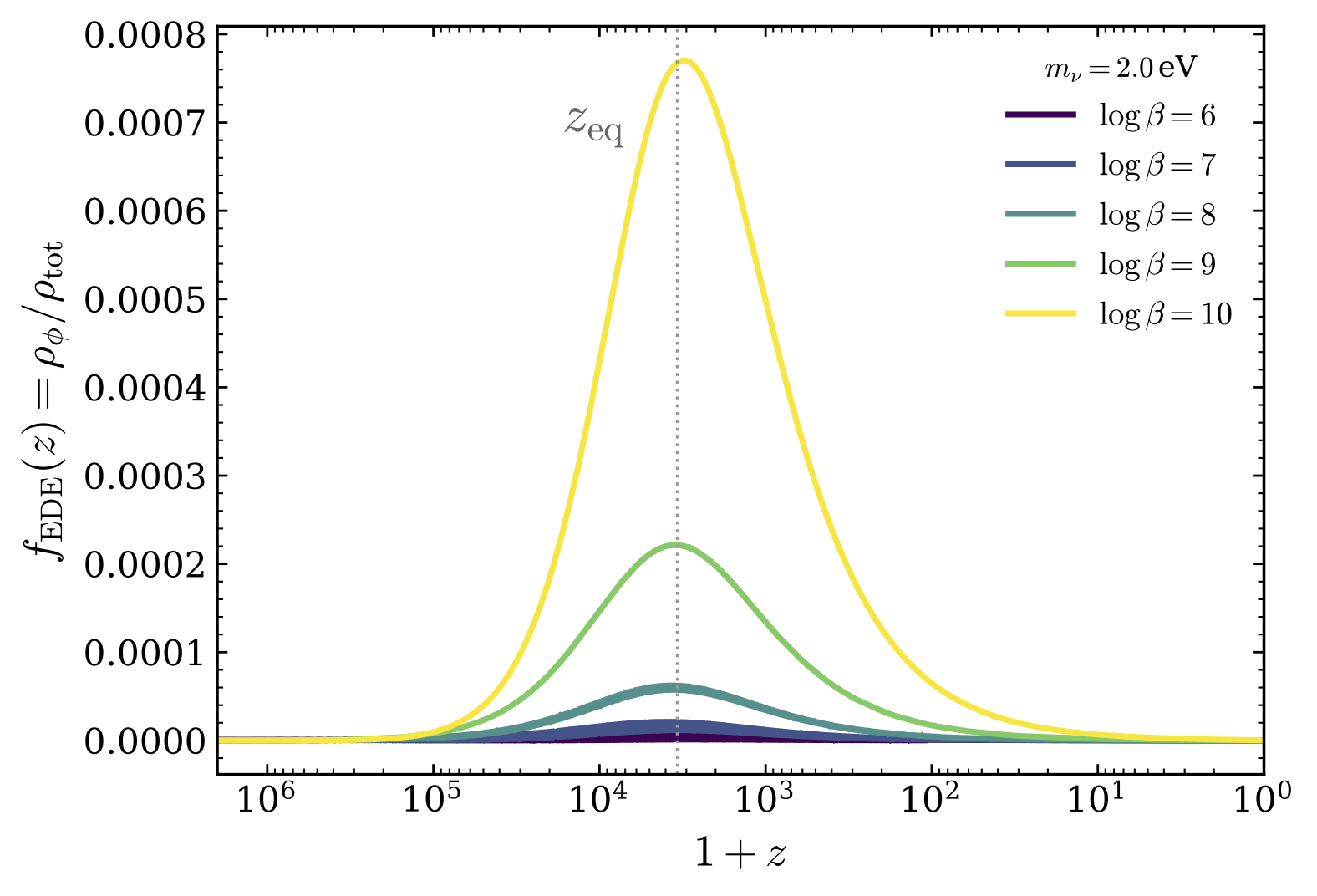}
    \includegraphics[height=2.25in]
    {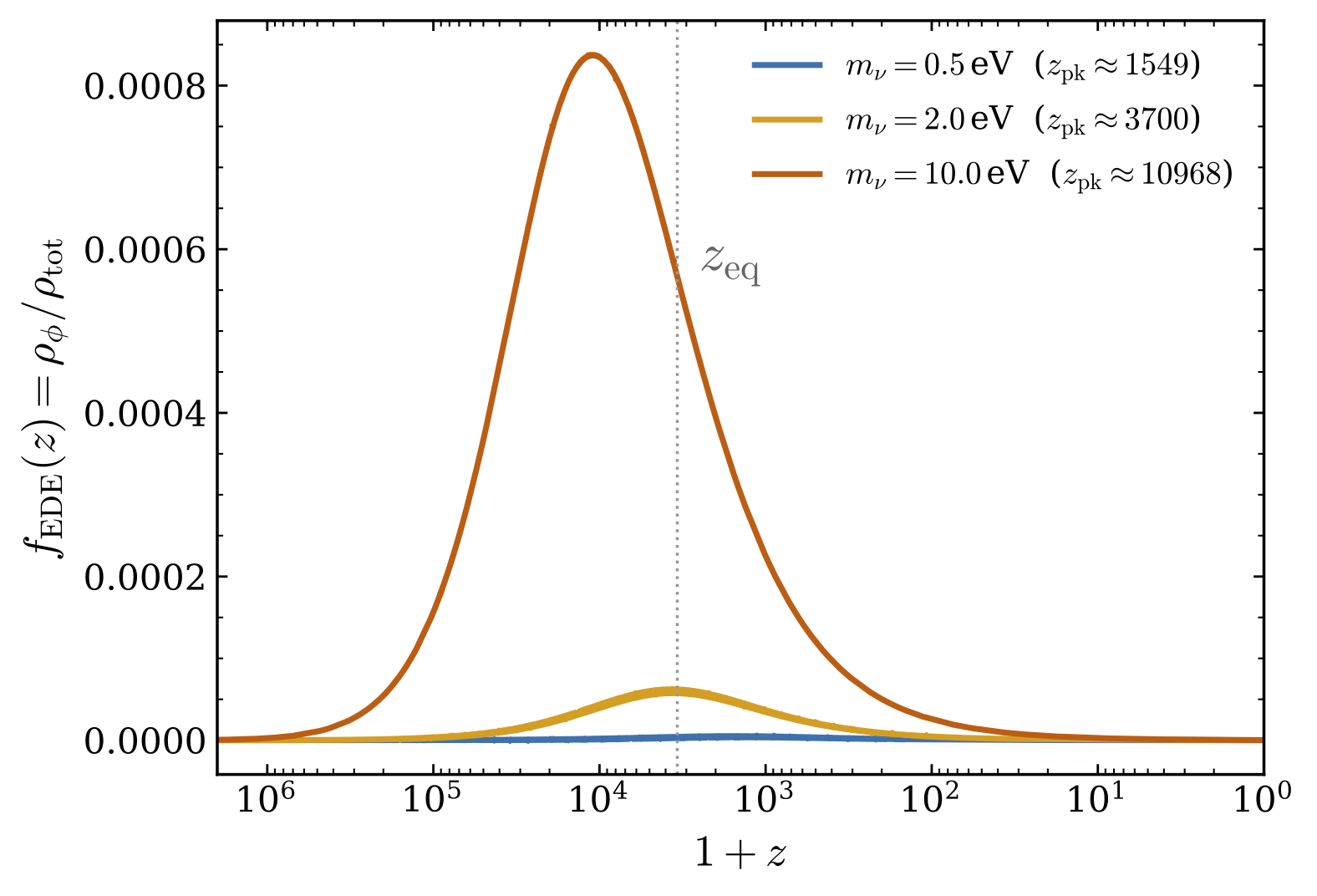}
    \caption{Scalar-field fractional energy density throughout the simulation using the quartic potential. \emph{Left:} Varying the strength of the neutrino-scalar field coupling via $\beta$. A smaller $\beta$ yields a larger field excursion and thus results in a larger $f_{\rm EDE}$, at the cost of pushing the field toward the edge of the EFT. \emph{Right:} Varying the interacting-neutrino mass $m_\nu$. Increasing both the neutrino mass $m_\nu$ and the coupling parameter $\beta$ also shifts the peak to higher redshifts, into regimes which would have a significant impact on data. }
    \label{fig:fractionalenergydensity_example}
    \end{figure}

\section{Discussion and Conclusions}
\label{sect:discussion}

In this work, we investigated whether neutrino-assisted early dark energy ($\nu$EDE) can generate a sufficiently large scalar energy density near matter-radiation equality to alleviate the Hubble tension, focusing on representative convex potentials. The neutrino coupling provides a physical mechanism for controlling the field's evolution and the timing of the EDE contribution, potentially alleviating the coincidence problem of conventional EDE.

For the convex potentials and neutrino-driven trajectories considered here, we have derived an approximate upper bound on the peak EDE fraction. For trajectories that adiabatically track the effective-potential minimum, the equilibrium condition and convexity of the bare potential bound the scalar energy density in terms of the neutrino stress-energy trace. Combining this with the EFT restriction on the coupling yields an estimated upper bound of $f_{\rm EDE}\lesssim \mathcal{O}(10^{-2})$ for a benchmark interacting-neutrino mass of $0.5\,\mathrm{eV}$, below the $f_{\rm EDE}\sim0.1$ typically required to appreciably alleviate the Hubble tension.

We tested this picture numerically with a background-level MCMC scan of the parameter space and two different convex potentials, a quartic potential and an axion-like potential.
The data prefer a small fractional energy density ($f_{\rm EDE}<3.9\times10^{-4}$ ($95\%$~CL) for the quartic potential and $f_{\rm EDE}<3.0\times10^{-3}$ ($95\%$~CL) for the axion), far below the $\sim10\%$ required to mitigate the Hubble tension, and the inferred Hubble constant remains near its CMB value.
The numerical results are consistent with the small EDE fractions anticipated by our analytical estimate for the representative models investigated.

Our results suggest several directions for future investigation. In particular, it would be interesting to explore whether non-convex potentials or more general coupling functions and field trajectories can produce a larger EDE fraction while retaining a neutrino-driven trigger and a controlled EFT.

\section{Acknowledgments}
We thank William Giar\`{e} and Sergio Sevillano Mu\~{n}oz for helpful discussions during this project. 
This work made use of computational resources provided by the Marmalade cluster at the University of Pennsylvania.
M.G.~is supported by the U.S. Department of Energy, Office of Science, Office of Advanced Scientific Computing Research, Department of Energy Computational Science Graduate Fellowship under Award Number DE-SC0023112.
M-X.L.~is supported in part by the Canadian Institute for Theoretical Astrophysics (CITA) National Fellowship.
J.S.~acknowledges support from National Aeronautics and Space Administration (NASA) under Grant No.~80NSSC24K0898. The work of MT and JK is supported in part by DOE (HEP) Award No. DE-
SC0013528.
T.K. was supported by the Kavli Institute for Cosmological Physics at the University of
Chicago through an endowment from the Kavli Foundation.

This report was prepared as an account of work sponsored by an agency of the United States Government. Neither the United States Government nor any agency thereof, nor any of their employees, makes any warranty, express or implied, or assumes any legal liability or responsibility for the accuracy, completeness, or usefulness of any information, apparatus, product, or process disclosed, or represents that its use would not infringe privately owned rights. Reference herein to any specific commercial product, process, or service by trade name, trademark, manufacturer, or otherwise does not necessarily constitute or imply its endorsement, recommendation, or favoring by the United States Government or any agency thereof. The views and opinions of authors expressed herein do not necessarily state or reflect those of the United States Government or any agency thereof.

\appendix

\section{Additional Tests of the Neutrino-Assisted Mechanism}
\label{app:enhancing}

Here we present additional background calculations exploring the dependence of our results on the coupling parameter $\xi$, the shape of the bare potential, the form of the conformal coupling, and the interacting-neutrino mass. These tests investigate the robustness and limitations of our analytical estimate for representative model choices.

\subsection{Increasing the coupling parameter $\xi$}
\label{app:increasing_c}

For the quadratic coupling considered in this work, the analytical bound Eq.~\eqref{eq:fede_vmin_final} increases with $\xi = \beta\bar\phi/\mpl$. One might therefore hope to obtain a larger $f_{\rm EDE}$ by increasing $\xi$ beyond the EFT requirement $\xi\lesssim1$. However, this takes the coupling minimum beyond the scale $\mathcal{M}=\mpl/\beta$ controlling the expansion, where neglected higher-order terms may become important and our analytical estimate is no longer reliable. Furthermore, for $\xi=2$, the conformal factor (Eq.~\eqref{eqn:couplingfunction}) vanishes at $\bar\phi$, while for $\xi>2$ it crosses zero between $\phi=0$ and $\bar\phi$. Such configurations cannot describe a regular conformal coupling throughout this field interval.

\subsection{Shape of the bare potential}
\label{app:potential_shape}

Our analytical bound Eq.~\eqref{eq:fede_vmin_final} applies to convex bare potentials, but does not establish that the peak EDE fraction is independent of the potential's shape. To further test the bound, we consider a sextic potential $V=\tfrac16\lambda\phi^6$. For a monomial potential $V\propto\phi^n$, the oscillation-averaged equation of state is $w_\phi=(n-2)/(n+2)$~\cite{Turner:1983he}. The sextic potential therefore gives $w_\phi=1/2$, compared with $w_\phi=1/3$ for the quartic potential, allowing the scalar energy density to dilute more rapidly after the peak.

\begin{figure}[h!]
    \centering
    \includegraphics[height=2.25in]
    {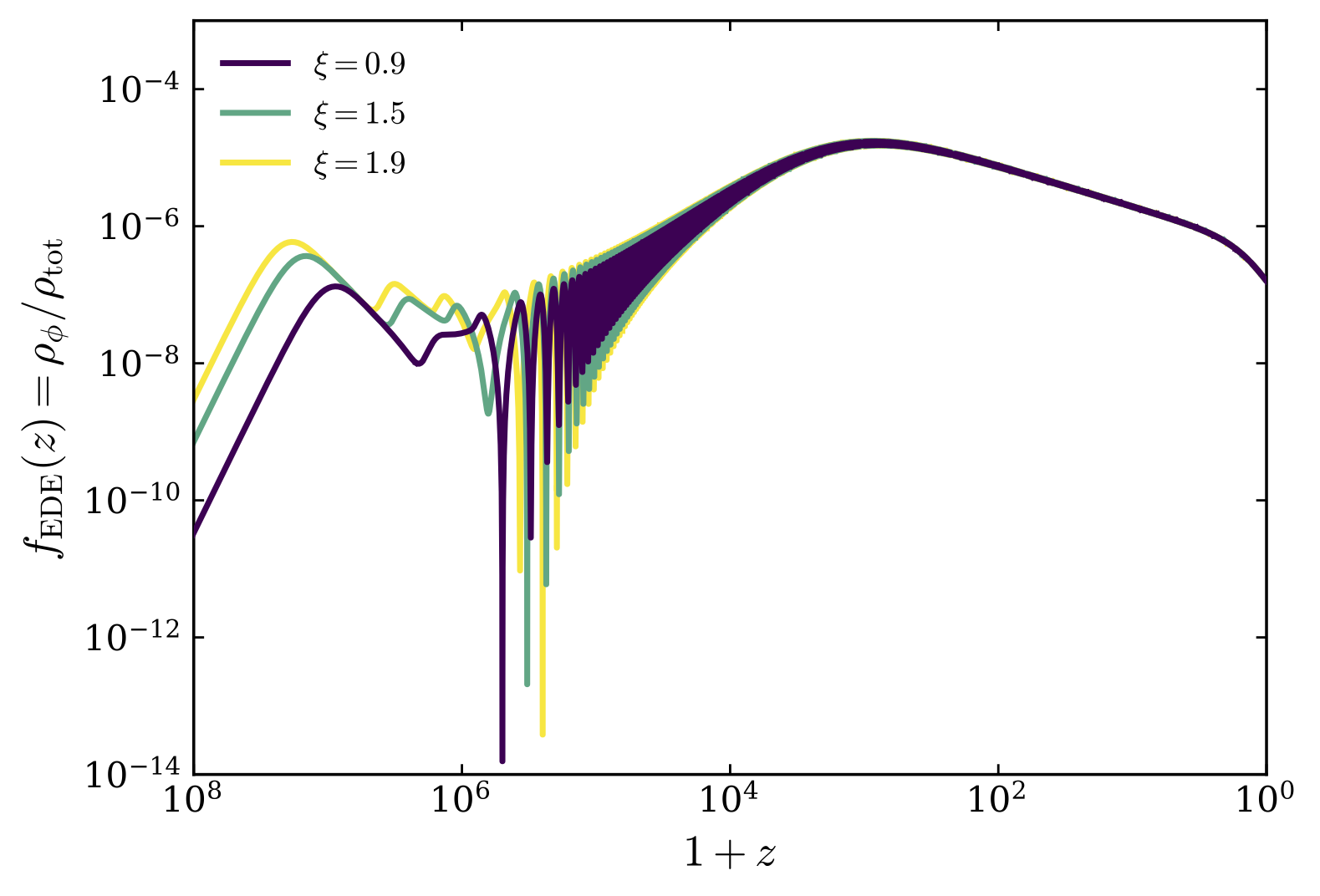}
    \includegraphics[height=2.25in]{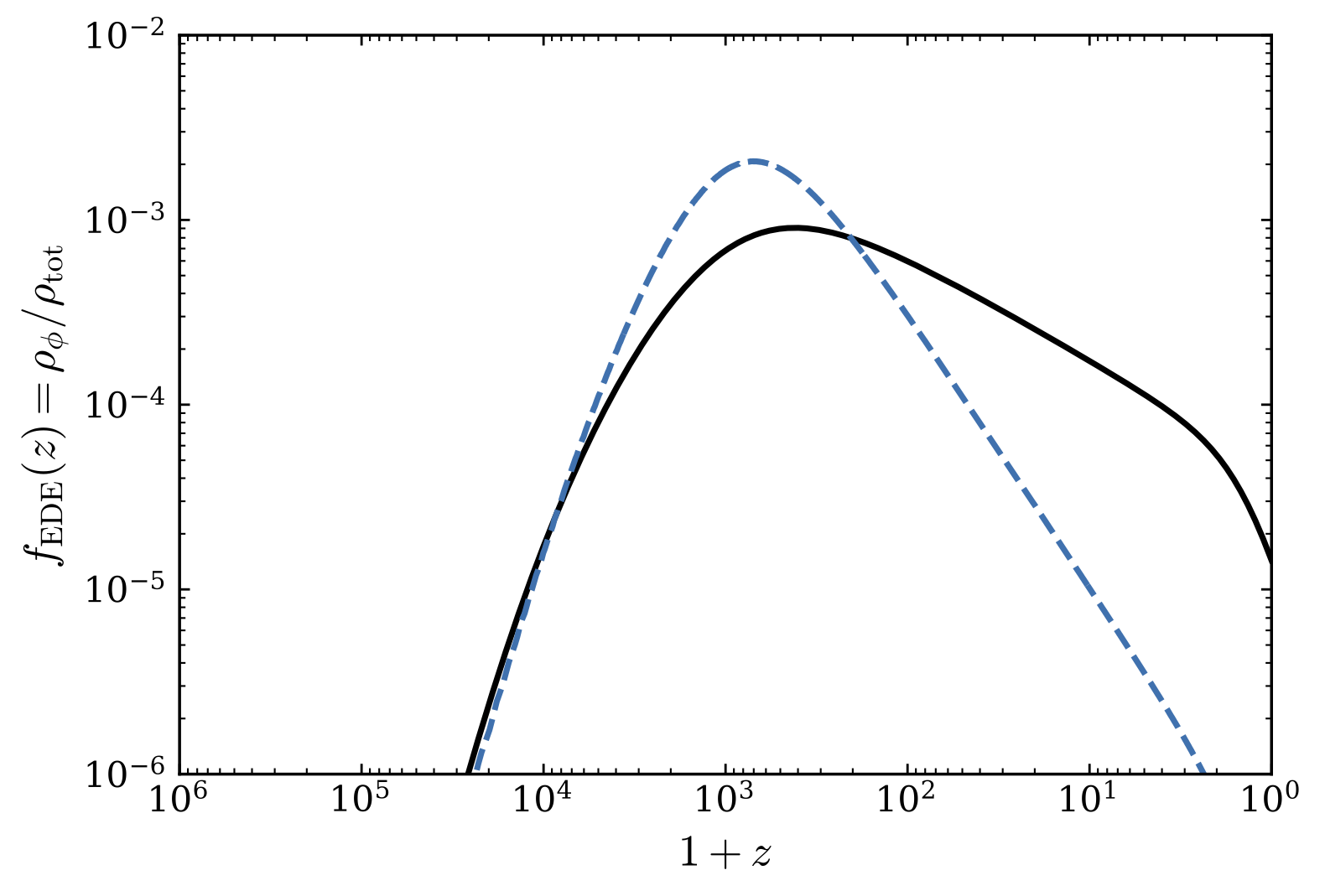}
    \caption{\textit{Left:} $f_{\rm EDE}(z)$ for the sextic potential $V=\tfrac16\lambda\phi^6$ at $\xi=0.9,\,1.5,\,1.9$ ($\ln{\beta} =6.9$, $m_\nu=0.5$~eV). The peak fraction ($\simeq1.7\times10^{-5}$) and its location are essentially independent of $\xi$. \textit{Right:} $f_{\rm EDE}(z)$ for the axion potential at $\xi=0.99$ under the quadratic coupling (solid black line) and a bounded cosine coupling (dotted blue) $A=1-\tfrac{\xi}{2}[1+\cos(\pi(\phi-\bar\phi)/\bar\phi)]$ with $A(\bar\phi)=1-\xi$. The runs with $\xi>1$ are included to illustrate the dependence on the coupling parameter beyond the assumed EFT regime.
}
    \label{fig:fede_largec_phi6}
    \end{figure}

The corresponding background evolution is shown in Fig.~\ref{fig:fede_largec_phi6}. For the parameters examined, the peak fraction remains small, $f_{\rm EDE}\simeq1.7\times10^{-5}$, with little variation between the different runs. These results are consistent with our analytical estimate and demonstrate that a small peak fraction can also arise for a convex potential with faster post-peak dilution.

\subsection{Form of the conformal coupling}
\label{app:coupling_shape}

We also investigated whether changing the form of the conformal coupling could increase the peak EDE fraction. Motivated by axion-like constructions~\cite{Khoury:2025txd,Khoury:2026svx}, we considered a bounded cosine coupling,
$A(\phi)=1-\tfrac{\xi}{2}[1+\cos(\pi(\phi-\bar\phi)/\bar\phi)]$, with $A(\bar\phi)=1-\xi$.
As shown in the right-hand panel of Fig.~\ref{fig:fede_largec_phi6}, for the parameters examined the peak EDE fraction increases from $f_{\rm EDE}\simeq8\times10^{-4}$ for the quadratic coupling to $f_{\rm EDE}\simeq 2\times10^{-3}$ for the cosine coupling. Although the latter produces a somewhat larger EDE fraction, it remains well below the value required to alleviate the Hubble tension. This provides an additional example in which modifying the coupling function does not produce a sufficiently large EDE contribution, although our analytical bound does not directly apply to this alternative coupling.

\subsection{Increasing the neutrino mass}
\label{app:neutrino_mass}

Finally, since our analytical estimate depends on the neutrino trace $(\rho_\nu-3p_\nu)|_{\rm MRE}$, one might hope to increase the peak EDE fraction by increasing the interacting-neutrino mass $m_\nu$. However, increasing the mass also causes the neutrino to become non-relativistic at an earlier epoch, potentially shifting the neutrino-driven dynamics away from MRE. The coincidence that motivates this construction is precisely that the neutrino transition can occur around MRE for a mass of order $0.5$~eV.

Increasing the neutrino mass is also constrained by laboratory measurements. The KATRIN experiment places a model-independent upper limit on the effective electron-neutrino mass, $m_\beta<0.45$~eV ($90\%$~CL)~\cite{KATRIN:2024cdt}, although this does not directly constrain an arbitrary individual mass eigenstate. Standard cosmological bounds on the sum of neutrino masses are considerably tighter~\cite{DESI:2024mwx,Planck:2018vyg}, but assume a standard neutrino cosmology and therefore cannot be applied directly to our scalar-neutrino coupling. Increasing $m_\nu$ may thus enhance the neutrino contribution, but it also changes the timing of the mechanism and is subject to additional observational constraints.

\section{Perturbations}
\label{appendixA:perturbations}

Testing the $\nu$EDE scenario against CMB and large-scale-structure data in principle requires evolving the coupled perturbations alongside the background.
We implemented the full perturbative treatment of both the interacting neutrinos and the scalar field, documented here. 
The peak EDE fraction is determined by the homogeneous background evolution, while the coupled perturbations produce differences in the CMB temperature power spectrum at approximately the $2\%$ level for the representative model considered. 
Because solving the full Boltzmann hierarchy is computationally expensive and does not alter the quantity our bound constrains, the main analysis uses background observables only.
We present the perturbative formalism and a representative comparison here for completeness.

\subsection{Set-Up}
We work in the Einstein frame in synchronous gauge,
\begin{equation}
    \dd s^2=a^2(\tau)\left[-\dd\tau^2+(\delta_{ij}+h_{ij})\dd x^i \dd x^j\right]\,,
\end{equation}
with the coupling function Eq.~\eqref{eqn:couplingfunction}, for which the Jordan
frame metric $\tilde g_{\mu\nu}=A^2(\phi)g_{\mu\nu}$ reads
\begin{equation}\label{eq:JFsync}
    \dd \tilde s^2=a_J^2(\tau)\left[-\left(1+2\,\gamma(\phi_0)\,\delta\phi\right)\dd\tau^2
    +\left(\delta_{ij}+h_{ij}+2\,\gamma(\phi_0)\,\delta\phi\,\delta_{ij}\right)\dd x^i \dd x^j\right]\,,
\end{equation}
where $\gamma(\phi_0)\equiv \dd\ln A/\dd\phi|_{\phi_0}$ and a prime denotes $\dd/\dd\tau$.\footnote{Equation~\eqref{eq:JFsync} is a hybrid of the synchronous and conformal Newtonian gauges. At linear order the two treatments can be checked against one another and agree.}

\subsection{Scalar field perturbations}

The scalar field equation of motion contains a coupling to the neutrino stress-energy trace proportional to $d\ln A/d\phi$. Perturbing this coupling gives
\begin{equation}
\label{eq:Phiperturbation}
\delta\phi''+2\mathcal{H}\delta\phi'+ k^2\delta\phi+a^2\frac{\dd^2 V}{\dd\phi^2}\delta\phi
+\frac{h'}{2}\phi'+a^2\frac{\dd\ln A}{\dd\phi}(\delta\rho_\nu-3\delta P_\nu)
+a^2\frac{\dd^2\ln A}{\dd\phi^2}\bigg\vert_{\phi_0}(\rho_\nu-3 P_\nu)\,\delta\phi=0\,.
\end{equation}
For an exponential coupling $A(\phi)\sim\exp(\beta\phi/\mpl)$ the final term vanishes, since $\dd^2\ln A/\dd\phi^2=0$.
For our generic coupling function, this term must be retained.

\subsection{Neutrino Boltzmann Hierarchy}

The interacting neutrinos follow geodesics of the Jordan-frame metric.
Writing the comoving momentum as $q_i=a_J p_i=q\hat n_i$, the mass-shell condition gives $P_0=-\epsilon(q)$ with $\epsilon(q)=\sqrt{q^2+a_J^2 m_\nu^2}$.
Since $q=a_J p$ and the proper momentum redshifts as $p\sim a^{-1}$, the variable $q$ is frame-independent. 

The background distribution is the frozen Fermi--Dirac distribution,
\begin{equation}
    f_0(q)=\frac{g_\nu}{(2\pi\hbar)^3}
    \frac{1}{e^{q/(k_B T_0)}+1}\,,
\end{equation}
where $T_0$ is the comoving neutrino temperature. 
Because the neutrinos decouple while relativistic, we take $\epsilon(q)\simeq q$ in the exponent and so use the frozen (massless) distribution throughout the simulation. This is standard in the \textsc{class} code. 
The interacting-neutrino temperature is related to the Einstein-frame photon temperature by
\begin{equation}\label{eqn:neuttemp}
    T^\nu_{JF}=T^\gamma_{EF,0}\left(\frac{4}{11}\right)^{1/3}\frac{1}{a_{EF}}\frac{1}{A(\phi)}\,,
\end{equation}
so that $T^\nu_{JF,0}=T^\gamma_{EF,0}(4/11)^{1/3}/A(\phi_0)$ with $a_{EF}=1$ today.\footnote{Equation~\eqref{eqn:neuttemp} is strictly valid only after neutrino decoupling and $e^+e^-$ annihilation. However, as is standard in \textsc{class}~\cite{Lesgourgues:2011re,Blas:2011rf} we use it throughout, which has negligible effect, and we take $A(\phi_0)\approx1$, verifying this approximation holds in our runs.}

Perturbing the distribution as $f=f_0(q)[1+\Psi]$ as in~\cite{Ma:1995ey} and solving the geodesic equation in the Jordan frame (where no fifth-force appears, unlike in the Einstein frame) yields
\begin{equation}
\frac{\dd q}{\dd\tau}=-\frac{q}{2}\left[-2\eta'+(\hat n\cdot\hat k)^2(h'+6\eta')\right]
-i\,\epsilon(q)\,\gamma(\phi_0)\,k(\hat n\cdot\hat k)\,\delta\phi
-q\,\gamma(\phi_0)\,\delta\phi'
-q\,\gamma_{,\phi}(\phi_0)\phi_0'\,\delta\phi\,.
\end{equation}
We can substitute into the Boltzmann equation and expand $\Psi=\sum_l(-i)^l(2l+1)\Psi_l\,P_l(\hat k\cdot\hat n)$ to derive the hierarchy 
\begin{align}
\Psi_0'&=-\frac{qk}{\epsilon(q)}\Psi_1
+\frac{h'}{6}\frac{\dd\ln f_0}{\dd\ln q}
+\gamma(\phi_0)\frac{\dd\ln f_0}{\dd\ln q}\delta\phi'
+\gamma_{,\phi}(\phi_0)\phi_0'\,\delta\phi
\frac{\dd\ln f_0}{\dd\ln q}\,,
\label{eq:Psi_0}\\
\Psi_1'&=\frac{qk}{3\epsilon(q)}
\left[\Psi_0-2\Psi_2\right]
-\gamma(\phi_0)\frac{\epsilon(q)k}{3q}
\frac{\dd\ln f_0}{\dd\ln q}\delta\phi\,,
\label{eq:Psi_1}
\\
\Psi_2'&=\frac{qk}{5\epsilon(q)}\left[2\Psi_1-3\Psi_3\right]
    -\frac{\dd\ln f_0}{\dd\ln q}\left(\frac{h'}{15}+\frac{2\eta'}{5}\right),\\
\Psi_l'&=\frac{qk}{(2l+1)\epsilon(q)}\left[l\Psi_{l-1}-(l+1)\Psi_{l+1}\right]\,,\quad l\ge3\,.
\end{align}
The coupling modifies the two lowest moments, Eqs.~\eqref{eq:Psi_0}--\eqref{eq:Psi_1},
through the $\gamma(\phi)$ source terms, where $\gamma(\phi) \equiv d \ln{A(\phi)} / d\phi$ here.
The higher moments are unchanged from the
standard case~\cite{Ma:1995ey}.

Finally, the perturbed stress-energy tensor is evolved in the Einstein frame alongside the scalar field and the standard components. 
Transforming from the Jordan frame, the moments take their usual form~\cite{Ma:1995ey} with $a\to a_J$
in $\epsilon(q)$ and $T_0$ the Jordan-frame temperature,
\begin{align}
    \rho&=a^{-4}\!\int\!\dd^3 q\,\epsilon(q) f_0\,, &
    \delta\rho&=a^{-4}\!\int\!\dd^3 q\,\epsilon(q) f_0\Psi\,,\\
    P&=\frac{a^{-4}}{3}\!\int\!\dd^3 q\,\frac{q^2}{\epsilon(q)}f_0\,, &
    \delta P&=\frac{a^{-4}}{3}\!\int\!\dd^3 q\,\frac{q^2}{\epsilon(q)}f_0\Psi \,.
\end{align}
We have checked these equations against the coupled-neutrino treatments of~\cite{Brookfield:2005bz,Ichiki:2007ng}.

\subsection{Fluid approximation}
Evolving the full hierarchy, Eqs.~\eqref{eq:Psi_0}--\eqref{eq:Psi_1}, requires tracking $\Psi_l(q)$ on a grid of $N_q$ momenta and up to $l_{\max}$ multipoles for each interacting species, which drives up the cost of the perturbation solver.
On sub-horizon scales ($k\tau\gg1$) the free-streaming tower can be truncated at the shear multipole with an effective-sound-speed closure, so the neutrinos are described as an imperfect fluid with variables $\{\delta,\theta,\sigma\}$~\cite{Ma:1995ey,Hu:1998kj,Lesgourgues:2011rh}. 
We extend the \textsc{class} massive-neutrino fluid approximation to the interacting species, evolving only the density contrast $\delta$, velocity divergence $\theta$, and shear $\sigma$, with the scalar coupling entering as additional source terms.

With $w=P_\nu/\rho_\nu$, the adiabatic sound speed
$c_a^2=\tfrac{w}{3(1+w)}\!\left(5-\tilde p/p\right)$ (where $\tilde p$ is the pseudo-pressure~\cite{Lesgourgues:2011rh}), and effective sound and viscosity speeds $c_{\rm eff}^2,c_{\rm vis}^2$ set by the closure, the moments obey
\begin{align}
\delta' &= -(1+w)\!\left(\theta+\tfrac{h'}{2}\right)
    -3\frac{a'}{a}\left(c_{\rm eff}^2-w\right)\delta
    +3\frac{\dd\ln A}{\dd\phi}\phi'
    (w-c_{\rm eff}^2)\delta
    -3(1+w)\frac{\dd\ln A}{\dd\phi}\delta\phi'
    -3(1+w)\frac{\dd^2\ln A}{\dd\phi^2}
    \phi'\,\delta\phi\,,\\
\theta' &= -\frac{a'}{a}\left(1-3c_a^2\right)\theta
    +\frac{c_{\rm eff}^2}{1+w}k^2\delta-k^2\sigma
    +\frac{\dd\ln A}{\dd\phi}\,k^2\,\delta\phi
    -\frac{\dd\ln A}{\dd\phi}\,\phi'
    \left(1-3c_a^2\right)\theta\,,\\
\sigma' &= -3\!\left[\frac{a'}{a}\!\left(\tfrac23-c_a^2-\frac{\tilde p}{3p}\right)+\frac{1}{\tau}\right]\sigma
    +\frac{8}{3}\frac{c_{\rm vis}^2}{1+w}\,s_2\,(\theta+\textrm{metric})\,,
\end{align}
where the terms proportional to $\dd\ln A/\dd\phi$ are the scalar-coupling contributions absent in the standard case, $s_2$ is the usual shear factor, and the metric sources are written in synchronous gauge.
The shear equation closes the hierarchy at $l=2$.
Our default is the Ma--Bertschinger closure
$c_{\rm eff}^2=c_a^2$, $c_{\rm vis}^2=3wc_a^2$, but we also tested the Hu
\cite{Hu:1998kj} and \textsc{class}~\cite{Lesgourgues:2011rh} prescriptions.

The density and pressure perturbations that source the scalar field, Eq.~\eqref{eq:Phiperturbation}, are converted to the Einstein frame,
\begin{equation}
\delta\rho_\nu=\rho_\nu\,\delta+4\rho_\nu\frac{\dd\ln A}{\dd\phi}\,\delta\phi\,,
    \qquad
    \delta P_\nu=c_{\rm eff}^2\,\rho_\nu\,\delta+4P_\nu\frac{\dd\ln A}{\dd\phi}\,\delta\phi\,,
\end{equation} 

\subsection{Numerical Results}
\begin{figure}[h!]
    \centering
    \includegraphics[height=3in]
    {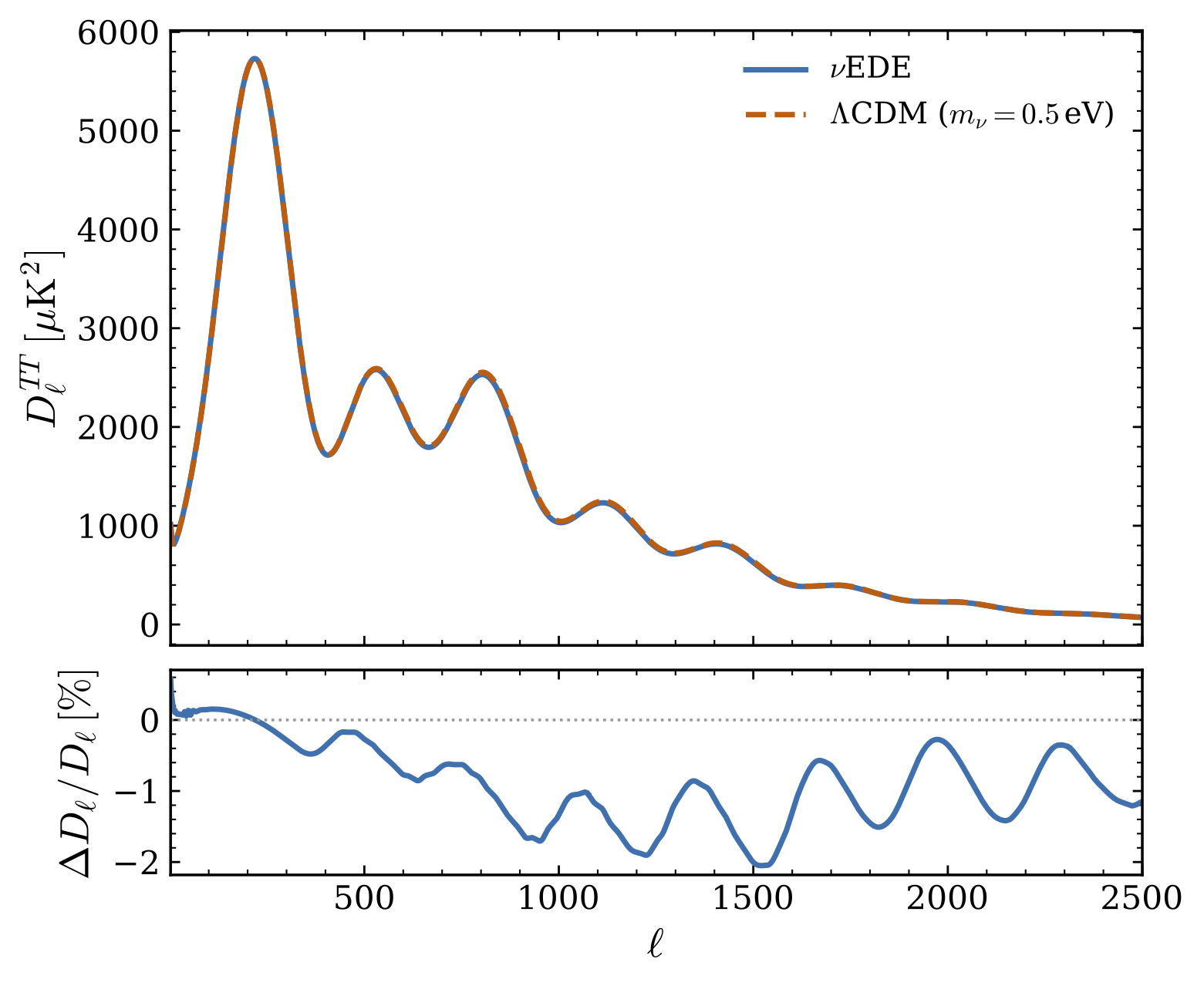}
    \caption{The CMB temperature (TT) angular power spectrum of the fiducial $\nu$EDE model (solid blue) compared to $\Lambda$CDM (dotted orange) with Planck 2018 parameters~\cite{Planck:2018vyg} and a massive neutrino with $m_\nu=0.5$~eV, as a function of multipole $\ell$. The lower panel shows the fractional difference between the spectra, with oscillations of approximately $2\%$ over the multipole range shown.}
    \label{fig:CMB_ttcomparison}
    \end{figure}

We implemented both the full hierarchy and the fluid approximation in a modified version of \textsc{class}.
Although including perturbations does not change the background evolution or the peak EDE fraction, since $f_{\rm EDE}$ is determined by the homogeneous scalar-field dynamics, 
the perturbations do leave an imprint on the CMB. 
Incorporating them would therefore be essential for accurate constraints with full CMB data. 
Figure~\ref{fig:CMB_ttcomparison} compares the TT angular power spectrum of our fiducial $\nu$EDE model to
$\Lambda$CDM.
The differences are approximately at the $2\%$ level over the multipole range shown, with an oscillatory pattern around the acoustic peaks. 

Although the fluid approximation accelerates the perturbation solve by a factor of $\sim\!140$  relative to the full hierarchy, a perturbation-level MCMC remains substantially more expensive than a background-only one.
Indeed, cosmic-variance-limited error bars for multipoles $\ell \gtrsim 200$ would distinguish between the full hierarchy and the fluid approximation, leading to incorrect constraints with the fluid approximation, making the true perturbative analysis even more prohibitive.
Since $f_{\rm EDE}$ is restricted at the background level from theoretical constraints, we restrict the main analysis to background observables, using the perturbative treatment only for the validation above.

\bibliography{bib}

\end{document}